\PassOptionsToClass{acmthm=false}{acmart}
\documentclass[acmsmall,10pt]{acmart}

\usepackage{mathtools}
\usepackage{array}
\usepackage{subcaption}
\usepackage{multirow}
\usepackage{stmaryrd}
\usepackage{dsfont}

\usepackage{mathbbol}

\usepackage[all]{xy}
\usepackage{qcircuit}

\AtEndPreamble{%
  \hypersetup{colorlinks=true,linkcolor=blue,urlcolor=blue,citecolor=blue}%
}

\newcommand{\sem}[1]{\llbracket #1\rrbracket}
\newcommand{\qv}{\mathit{qv}}
\newcommand{\act}{\mathit{act}}
\newcommand{\ListForm}{\mathit{Form}}
\newcommand{\Norm}{\textnormal{\textsc{Normalise}}}
\newcommand{\Extend}{\textnormal{\textsc{Extend}}}
\newcommand{\cat}{\mathbin{\smallfrown}}

\providecommand{\ket}[1]{\ensuremath{\lvert #1\rangle}}
\providecommand{\bra}[1]{\ensuremath{\langle #1\rvert}}

\newcommand{\hs}{\mathcal{H}}

\DeclareMathOperator{\tr}{tr}

\theoremstyle{acmplain}
\newtheorem{thm}{Theorem}[section]
\newtheorem{cor}{Corollary}[section]
\newtheorem{lem}{Lemma}[section]
\newtheorem{prop}{Proposition}[section]
\newtheorem{con}{Conjecture}[section]

\theoremstyle{acmdefinition}
\newtheorem{defn}{Definition}[section]
\newtheorem{exam}{Example}[section]
\newtheorem{prob}{Problem}[section]
\newtheorem{ques}{Question}[section]
\newtheorem{rem}{Remark}[section]

\newenvironment{theorem}{\begin{thm}}{\end{thm}}

\newenvironment{lemma}{\begin{lem}}{\end{lem}}

\newenvironment{example}{\begin{exam}}{\end{exam}}

\theoremstyle{acmplain}

\setcopyright{none}
\acmDOI{}
\acmISBN{}
\begin{document}
 
\title{Quantum Program Verification Needs a New SAT/SMT Solver}

\author{Mingsheng Ying}
 \affiliation{
  \department{}          
  \institution{Centre for Quantum Software and Information, University of Technology Sydney}          
    \city{Ultimo}
  \country{Australia}
}
\email{Mingsheng.Ying@uts.edu.au}       
 
\thanks{with paper note}

\begin{abstract} SAT/SMT solvers have become an enabling technology in classical program verification. In this paper, we show that a new form of SAT/SMT problem arises naturally in quantum program verification and has become a key bottleneck in the development of efficient verification tools. We then formalise this problem in a logical language of quantum predicates (also called effects in the quantum foundations literatures), analogous to Boolean propositional logic. Technically, we introduce the syntax of quantum predicates and develop a series of logical laws that enable their symbolic manipulation and reasoning. In particular, we establish an additive normal form for quantum predicates. Building on these results, we develop algorithms for solving the SAT/SMT problems for quantum predicates in additive normal form. We hope that these ideas and results lay a theoretical and algorithmic foundation for the design and implementation of dedicated SAT/SMT solvers for quantum program verification.
\end{abstract}


 
\maketitle
  
\section{Introduction} 

Quantum program verification emerged as a research area in the mid-2000s. Early work established several Hoare-style logics for quantum programs without unbounded loops \cite{Chad, Kaku}. The notion of the quantum weakest precondition was first introduced by D'Hondt and Panangaden \cite{DP06}. A (relatively) complete quantum Hoare logic (QHL) with unbounded loops was subsequently established in \cite{Ying11}. Over the past decade, quantum program verification has developed into an active research field. On the one hand, a variety of quantum program logics have been proposed, including quantum Hoare logic with classical variables \cite{Feng21, Ying26}, relational quantum Hoare logic \cite{Barthe20, Li, Unruh20}, quantum separation logic \cite{QS1, QS2, QS3}, and quantum incorrectness logic \cite{Yan}. On the other hand, a series of verification tools for quantum programs has been developed, including theorem provers based on program logics (such as QBricks \cite{Valiron}, QHLProver \cite{Liu19}, CoqQ \cite{Zhou23}, Qafny \cite{LiW, LiF} and QEDIA \cite{Ren26}); automata-based verification \cite{Chen}, certified implementation of Shor's algorithm \cite{Peng}; and tools for verifying quantum compilers \cite{Hie, Tao}.
More recently, quantum Hoare logic has also been employed in a framework developed by Google DeepMind and Google Quantum AI for AI-assisted discovery of formally verified quantum programs \cite{Google}.

Despite this substantial progress, existing verification tools have been successfully applied only to relatively small quantum programs. A major obstacle to scalability arises in QHL-based verification. In QHL, assertions such as preconditions and postconditions are represented by quantum predicates, namely Hermitian matrices. Consequently, the resulting verification conditions (VCs) are inequalities between Hermitian matrices. The scalability and efficiency of QHL theorem provers therefore hinge on reasoning about the positive semidefiniteness of large matrices, a computationally demanding task that quickly becomes infeasible as the size of the quantum system increases.

In classical program verification, VCs are logical formulas whose validity or satisfiability can often be decided efficiently using SAT (Satisfiability) and SMT (Satisfiability Modulo Theories) solvers. This observation has been a key factor behind the remarkable success of modern software verification. The central idea of this paper is that an analogous approach is possible for quantum program verification. Specifically, we show that checking VCs for quantum programs can be reduced to a novel class of SAT and SMT problems. This perspective shifts the focus from direct matrix reasoning to satisfiability solving and opens the possibility of leveraging highly optimized solver technology to improve the scalability of quantum program verification. However, this new class of SAT and SMT problems has not yet been formally identified or systematically studied. Therefore, we must first lay the theoretical groundwork.

The aim of this paper is to provide a precise formulation of the SAT/SMT problems arising in quantum program verification. We believe that such a formulation can serve as a foundation for the design and implementation of dedicated SAT/SMT solvers for quantum program verification, thereby significantly improving the scalability and efficiency of quantum program verification tools. Our main technical contributions are as follows:
\begin{enumerate}
\item We introduce a formal syntax for quantum predicates, enabling quantum SAT and SMT problems to be formulated at the syntactic level.
\item We develop a series of logical laws for symbolic manipulation of and reasoning about quantum predicates. In particular, we establish an additive normal form for quantum predicates and provide an algorithm for transforming arbitrary quantum predicates into this normal form.
\item We develop algorithms for solving quantum SAT and, under suitable assumptions, quantum SMT problems involving quantum predicates in additive normal form, thereby providing an algorithmic foundation for the design and implementation of dedicated quantum SAT/SMT solvers.
\end{enumerate}

The paper is organised as follows. In Section~\ref{sec-qvc}, we show how SAT and SMT problems arise naturally in quantum program verification. In Section~\ref{sec-language}, we introduce a logical language of quantum predicates in which these problems can be precisely formulated. A particularly important feature of this language is that quantum predicates can be parameterised by classical variables, enabling the specification of correctness properties of classical-quantum programs. In Section~\ref{sec-rules}, we establish a collection of logical laws governing the entailment and equivalence of quantum predicate formulas, thereby enabling their symbolic transformation and simplification. In particular, we establish an additive normal form for quantum predicates in Subsection~\ref{sec-normal-form}. In Section~\ref{sec-sat}, we first define the notions of satisfiability and validity for quantum predicate formulas. We then formally define the SAT problem for closed quantum predicates (i.e., those without free classical variables) and the SMT problem for quantum predicates parameterised by classical variables in Subsections~\ref{sec-nvar} and \ref{sec-cvar}, respectively. Algorithms for solving the quantum SAT and SMT problems are presented in Section~\ref{sec-sa-mt}. Finally, Section~\ref{sec-concl} concludes the paper and identifies several directions for future research.

\section{SAT/SMT Problems Arising in Quantum Program Verification}\label{sec-qvc}

To motivate the key ideas of this paper, we first review the basic framework of quantum program verification based on QHL (Quantum Hoare Logic). In particular, we show how a new class of SAT and SMT problems naturally arises in the verification of quantum programs.

\paragraph{\textbf{Quantum predicates as assertions}} An assertion specifies a property that should hold at a particular point during a program's execution. In classical programming, it is semantically modelled as a predicate on the program variables, i.e. a mapping from the domain of the program variables to the set $\{0,1\}$ of truth values. D'Hondt and Panangaden \cite{DP06} proposed to use a special class of the Hermitian operators (interpreted as observables in physics) as an assertion of a quantum program, i.e. operators between the zero operator $0$ and the identity operator $I$ on the Hilbert space of the programs. Following \cite{DP06}, these Hermitian operators are called quantum predicates in the quantum programming literature. Indeed, they have been called effects in the quantum foundations literature. 

D'Hondt and Panangaden \cite{DP06} further proposed to specify the correctness of a purely quantum program $P$ (without classical variables) by a quantum Hoare triple:
\begin{equation}\label{H-triple}
\{A\}\ P\ \{B\},
\end{equation}
where the precondition $A$ and postcondition $B$ are quantum predicates on the Hilbert space of $P$. The quantum Hoare triple (\ref{H-triple}) is interpreted in \cite{DP06} as follows: for every input quantum state represented by a density operator $\rho$, the following inequality holds:
\begin{equation}\label{HH-triple}
\tr(A\rho)\leq \tr(B\llbracket P\rrbracket(\rho)).
\end{equation}
Here, $\tr(\cdot)$ denotes the trace of a matrix, and $\llbracket P\rrbracket$ denotes the denotational semantics of program $P$, which is mathematically modelled as a quantum operation, i.e. a completely positive trace-nonincreasing map from density matrices to themselves, also a called quantum channel. Thus, $\llbracket P\rrbracket(\rho)$ is the output state produced by executing $P$ on input $\rho$. According to the postulates of quantum mechanics, $\tr(A\rho)$ can be interpreted as the degree to which the input state $\rho$ satisfies the precondition $A$, while $\tr(B\llbracket P\rrbracket(\rho))$ measures the degree to which the output state $\llbracket P\rrbracket(\rho)$ satisfies the postcondition $B$. 

\paragraph{\textbf{QHL for purely quantum programs}} It was observed in \cite{Ying11} that inequality (\ref{HH-triple}) should be viewed as a quantitative analogue of the total-correctness interpretation of a Hoare triple in classical program verification, and the partial-correctness interpretation of the quantum Hoare triple (\ref{H-triple}) is given in \cite{Ying11} as follows: for every input quantum state represented by a density operator $\rho$, the following inequality holds:
\begin{equation}\label{HP-triple}
\tr(A\rho)\leq \tr(B\llbracket P\rrbracket(\rho)) +[\tr(\rho)-\tr(\llbracket P\rrbracket(\rho))].
\end{equation} The last term $\tr(\rho)-\tr(\llbracket P\rrbracket(\rho))$ in inequality (\ref{HP-triple}) denotes the probability that program $P$ with input $\rho$ does not terminate. We write $\models_{\mathit{par}}\{A\}\ P\ \{B\}$ and $\models_{\mathit{tot}}\{A\}\ P\ \{B\}$ for partial and total correctness, respectively. 

For both partial and total correctness, a (relatively) complete QHL was established in \cite{Ying11} for purely quantum programs written in the \textbf{qWhile}-language defined by the following syntax:
\begin{equation}\label{qwhile}\begin{split}P::=\ \mathbf{skip}\ |\ q:=|0\rangle\ |\ U[\overline{q}]\ |\ P_1;P_2\ &|\ \mathbf{if}\ (\square m\cdot M[\overline{q}]=m\rightarrow P_m)\ \mathbf{fi}
\\ &|\ \mathbf{while}\ M[\overline{q}]=1\ \mathbf{do}\ P\ \mathbf{od}\end{split}
\end{equation} where $U$ is from a given set $\mathcal{G}$ of basic quantum gates, and $M$ from a given set $\mathcal{M}$ of basic measurements. The QHL proof system for partial correctness is presented in Figure \ref{fig QProof}, and as in classical programming, the proof system for total correctness can be obtained by adding ranking functions into the one for partial correctness.  
 \begin{figure}[h]\centering
\begin{equation*}\begin{split}
&({\rm Ax.Sk})\ \ \ \ \{A\}\mathbf{Skip}\{A\}\qquad ({\rm Ax.In})\ \ \ \left\{\sum_{n}|n\rangle_q\langle 0|A|0\rangle_q\langle
n|\right\}q:=|0\rangle\{A\} \\ &({\rm Ax.UT})\ \ \ 
\left\{U^{\dag}PU\right\} U\overline{q}\{P\}\qquad\quad ({\rm R.SC})\ \ \ 
\frac{\{A\}P_1\{B\}\ \ \ \ \ \ \{P\}P_2\{C\}}{\{A\}P_1;P_2\{C\}}\\ 
&({\rm R.IF})\ \ \ \ \ \ \ \ \ 
\frac{\left\{A_m\right\}P_m\{B\}\ {\rm for\ all}\ m}{\left\{\sum_m
M_m^{\dag}A_mM_m\right\}\mathbf{if}\ (\square m\cdot
M[\overline{q}]=m\rightarrow P_m)\ \mathbf{fi}\{B\}}\\ 
&({\rm R.LP})\ \ \ \ \ \ \ \ \ 
\frac{\{B\}P\left\{M_0^{\dag}AM_0+M_1^{\dag}BM_1\right\}}{\left\{M_0^{\dag}AM_0+M_1^{\dag}BM_1\right\}\mathbf{while}\
M[\overline{q}]=1\ \mathbf{do}\ P\ \mathbf{od}\{A\}}\\ 
&({\rm R.Or})\ \ \ \ \ \ \ \ \ \frac{A\sqsubseteq
A^{\prime}\ \ \ \ \{A^{\prime}\}P\{B^{\prime}\}\ \ \ \
B^{\prime}\sqsubseteq B}{\{A\}P\{B\}}
\end{split}\end{equation*}
\caption{Proof system for partial correctness of quantum programs}\label{fig QProof}
\Description{Inference rules for partial correctness in quantum Hoare logic.}
\end{figure}
  
\paragraph{\textbf{Quantum program verification based on QHL}} Two verification tools for quantum programs based on QHL have been implemented in \cite{Liu19} and \cite{Zhou23} in Isabelle/HOL and Rocq, respectively. They have been used in formally verifying several  textbook quantum algorithms, including Grover’s search algorithm, the HHL algorithm for solving linear equations, quantum phase estimation and the hidden subgroup problem algorithm. 

Similar to classical program verification, quantum program verification using these tools proceeds by specifying the desired behaviour using preconditions and postconditions, annotating the program with assertions (particularly loop invariants) and deriving a series of verification conditions (VCs for short) through syntax-directed QHL proof rules. By the rule (R.SC) for sequential composition, once these VCs are proved, the correctness of the program with respect to its specification is established. However, there is a fundamental difference between the classical and quantum cases: the VCs for a classical program are usually written as first-order logic formulas and these conditions can then be discharged using SMT solvers or interactive proof assistants, whereas the VCs for a quantum program would be a family of inequalities between Hermitian operators. This point can be clearly seen by inspecting the defining inequalities (\ref{HH-triple}) and (\ref{HP-triple}) of partial and total correctness.   
Let $\llbracket P\rrbracket^\ast$ be the dual of quantum channel $\llbracket P\rrbracket$. Then for any $\rho$, it holds that $\tr(B\llbracket P\rrbracket(\rho))=\tr(\llbracket P\rrbracket^\ast(B)\rho).$ Consequently, the fact that inequality (\ref{HH-triple}) is always true for all density operators $\rho$ is equivalent to:
 \begin{equation}\label{HH-triple-1}A\sqsubseteq \llbracket P\rrbracket^\ast(B)
 \end{equation} where $\sqsubseteq$ stands for the L\"{o}wner order; that is, $A_1\sqsubseteq A_2$ is and only if $A_2-A_1$ is positive semidefinite. 
 Similarly, the fact that inequality (\ref{HP-triple}) is always true for all density operators $\rho$ is equivalent to:
 \begin{equation}\label{HP-triple-1}A\sqsubseteq \llbracket P\rrbracket^\ast(B)+\left(I-\llbracket P\rrbracket^\ast(I)\right).
 \end{equation}
  
 \paragraph{\textbf{Bottleneck of quantum program verification}}
Current verification tools for quantum programs can only handle relatively small examples. The main bottleneck to their scalability lies in checking verification conditions (VCs), which are expressed as inequalities between large matrices. For example, if a program involves $n$ qubits, then these matrices have dimension $2^n \times 2^n$. The overall aim of this paper is to mitigate this scalability challenge by combining the following two ideas:
 
 \textbf{(1) Quantum predicates need syntax}: 
 If one compares classical and quantum program verification carefully, one finds that the syntax of first-order logic plays a crucial role in the former. It provides an inductively defined structure for the VCs of classical programs, which in turn enables compositional reasoning the VCs; that is, checking larger VCs can often be reduced to checking smaller ones. It also separates proof from semantics, in the sense that formal proofs manipulate symbols according to syntactic rules rather than directly reasoning about their meanings, thereby enabling automated reasoning. However, following the approach of \cite{DP06}, early work on quantum program verification (see, e.g., \cite{Ying11,Barthe20}) defined quantum predicates directly as Hermitian matrices, without any underlying syntax. Without such a syntax, the compositional and automated reasoning techniques that are widely used in classical program verification cannot be applied. Instead, reasoning must ultimately be reduced to manipulating a $2^n \times 2^n$ matrix for a program involving $n$ qubits. It was only very recently that a syntactic representation of quantum predicates was introduced in \cite{Ying24, Ying25, Ying26} by defining several logical connectives for quantum predicates. These connectives are already used implicitly in the preconditions and postconditions of the QHL proof rules presented in Figure~\ref{fig QProof}. In the next section, we briefly review the syntax of quantum predicates. Building on it, in Section~\ref{sec-rules}, we will develop a series of syntactic, compositional laws for quantum predicates, enabling VCs for quantum programs to be manipulated and verified in a manner analogous to classical program verification.
 
\textbf{(2) New SAT/SMT problem emerge}: The VCs for a classical program are usually checked by an SMT solver. In classical logic, if we want to verify that a propositional formula $F$ is valid, we can use refutation to prove that $\neg F$ is unsatisfiable. This can be done by transforming $\neg F$ into a CNF (conjunctive normal form) and running an SAT solver on it. For a first-order formula $F$, one needs to use an SMT solver \cite{Leo11} which extends an SAT solver with decision procedures for the involved theories such as linear arithmetic, bit-vectors and arrays. The SMT solver translates  the Boolean structure of $\neg F$ to SAT, delegate atomic predicates to the appropriate theory solver, and then SAT and theory solvers cooperate to determine the (un)satisfiability of $\neg F$.

We hope to generalise the above approach into quantum program verification. To this end, let us first introduce:
\begin{defn}\label{def-sat-w}Let $C$ be a Hermitian matrix on a Hilbert space $\hs$. Then:\begin{enumerate}\item $C$ is pure state-satisfiable if there exists $|\psi\rangle\in\hs$ such that $\langle\psi|C|\psi\rangle>0$; 
\item $C$ is mixed state-satisfiable if there exists a density operator $\rho$ on $\hs$ such that $\tr(C\rho)>0$. 
\end{enumerate}
\end{defn} It is obvious that pure state-satisfiability and mixed state-satisfiability are equivalent. Now we can see the connection between quantum VCs and that SAT problems:
\begin{itemize}\item\textbf{Observation 1}: A VC for a quantum program as an matrix inequality, say $A\sqsubseteq B$, is equivalent to the unsatisfiability of Hermitian matrix $A-B$. \end{itemize}
Thus, we can exploit the syntax of quantum predicates and the laws developed in Section \ref{sec-rules} and transform $A-B$ into a certain kind of normal form, and develop a new kind of SAT solver to verify the VC $A\sqsubseteq B$.   

 \textbf{Classical-Quantum Programs}: To further illustrate why an SMT solver is needed for quantum program verification, we observe that the majority of quantum algorithms involve both classical and quantum computation and should therefore be implemented in a quantum programming language that supports classical variables, such as the language $\mathbf{qWhile}^+$ introduced in \cite{Ying26}, whose syntax is defined as follows:
\begin{equation}\label{syntax+}\begin{split}P::=\ \mathbf{skip}\ &|\ x:=e\ |\ q:=|0\rangle\ |\ U(\overline{t})[\overline{q}]\ |\ x:=M[\overline{q}]\ |\ P_1;P_2 \\
&|\ \mathbf{if}\ b\ \mathbf{then}\ P_1\ \mathbf{else}\ P_0\ \mathbf{fi}\ |\ \mathbf{while}\ b\ \mathbf{do}\ P\ \mathbf{od}
\end{split}\end{equation} where quantum gate $U$ is \textit{parameterised} by a sequence $\overline{t}$ of classical expressions, and the outcome of measurement $M$ is stored in classical variable $x$. The correctness of a quantum program $P$ in $\mathbf{qWhile}^+$ should be specified as a Hoare triple of the following form \cite{Ying26}: 
 \begin{equation}\label{cq-triple}\{F,A\}\ P\ \{G,B\}
 \end{equation} where $F, G$ are first-order logical formulas describing the properties of classical variables, and $A,B$ are quantum predicates \textit{parameterised} by classical variables. A Hoare-style logic $\mathit{QHL}^+$ for reasoning about quantum programs in $\mathbf{qWhile}^+$ is established in \cite{Ying26}. Here, we omit its details and only point out that the VCs in the verification of quantum programs using $\mathit{QHL}^+$ are of the form:
 \begin{equation}\label{entail}\Sigma\models A\sqsubseteq B
 \end{equation} where $\Sigma$ is a set of classical first-order logical formulas, and $A,B$ are quantum predicates \textit{parameterised} by classical variables. The entailment (\ref{entail}) means that for any interpretation of the classical first-order language and for any assignment $\sigma$ of classical variables, if $\sigma\models\Sigma$, then $\sigma(A)\sqsubseteq\sigma(B)$, where $\sigma(A), \sigma(B)$ are the matrices represented by $A, B$ in the classical state $\sigma$, respectively. To see the connection between VCs of the form (\ref{entail}) and SMT problems, let us introduce:
 \begin{defn}\label{def-sat-p}Let $\Sigma$ be a first-order theory and $C$ a Hermitian operator on a Hilbert space $\hs$, parameterised by classical variables. Then $C$ is satisfiable modulo the theory $\Sigma$ if there exist an interpretation of the first-order language, a classical state $\sigma$ and a quantum state $|\psi\rangle\in\hs$ such that $\sigma\models\Sigma$ and $\langle\psi|\sigma(C)|\psi\rangle>0$. 
 \end{defn}
 Therefore, we have:
 \begin{itemize}\item \textbf{Observation 2}: A VC $\Sigma\models A\sqsubseteq B$ is equivalent to the unsatisfiability of matrix $A-B$ (parameterised by classical variables) modulo the theory $\Sigma$. 
 \end{itemize}
 
 It should be noted that the matrix $C$ in Definitions \ref{def-sat-w} and \ref{def-sat-p}, as well as the matrices $A,B$ in Observations 1 and 2, will typically be represented using the syntax of quantum predicates introduced in the next section.
 
\section{Quantum Predicate Formulas and Their Semantics}\label{sec-language}

As we saw in the previous section, quantum program verification requires a new kind of SAT and SMT solvers to efficiently discharge the verification conditions (VCs). The notion of satisfiability was defined in Definitions~\ref{def-sat-w} and \ref{def-sat-p} for quantum predicates $C$ that lack an explicit syntactic structure. Directly solving the corresponding SAT and SMT problems would require manipulating exponentially large matrices as the number of qubits increases. Experience from classical SAT and SMT research has demonstrated the crucial role of exploiting the syntactic structure of the logical formulas under consideration. To bring this advantage to quantum SAT and SMT solving, following \cite{Ying24, Ying25, Ying26}, we introduce in this section quantum predicate formulas (QPFs) as a formal syntax for representing quantum predicates, and define their semantics.

In the previous literature (e.g. \cite{DP06, Ying11}), a quantum predicate is defined as a Hermitian operator bounded between the zero operator $0$ and the identity operator $I$. In this paper, however, we adopt a broader notion of quantum predicates, allowing them to be arbitrary Hermitian operators without the requirement that they be bounded by $0$ and $I$. The motivation for this extension is that it enables us to conveniently handle the sum and difference of quantum predicates (e.g. as in Equation~(\ref{HP-triple-1})). We also emphasize that the calculus of quantum predicates developed in this paper is more closely analogous to classical propositional calculus than to classical predicate calculus, the latter being another name for first-order logic with quantifiers.

\subsection{Syntax}
Let us fix a countably infinite set of qubit variables, ranged over by meta-variables $q, q_1,q_2,...$. We assume a given set $\mathcal{G}$ of basic quantum gate symbols, possibly parameterised by classical variables and expressions; for example $\mathcal{G}=\left\{H,T,\mathit{CNOT},R_x(\frac{2\pi-\theta}{3})\right\}$, where $R_x$ denotes a rotation about the \(x\)-axis of the Bloch sphere, and the rotation angle \(\frac{2\pi-\theta}{3}\) is an expression with classical variable $\theta$ (see Subsection 3.1 of \cite{Ying26} for detailed description). We also assume a set $\mathcal{M}$ of basic measurements, and each measurement $M\in\mathcal{M}$ is given as a family of measurement operators $M=\{M_m\}$ such that $\sum_m M_m^\dag M_m=I$ (normalisation condition); for example the single-qubit measurement in the computational basis consists of measurement operators $|0\rangle\langle 0|, |1\rangle\langle 1|$.  

QPFs can be understood as the quantum counterpart of Boolean expressions. 
They are generated from atomic quantum predicates $\mathbf{0}_q$'s and $\mathbf{1}_q$'s using logical connectives $\cdot$ (scalar product), $\otimes$ (tensor product), $+$ (addition), basis transfer $[i\rhd j]$, $U[\overline{q}](\cdot)$ (quantum gate) and $M_m[\overline{q}](\cdot)$ (measurement operator). 
More precisely, we have: 
\begin{defn}[Quantum predicate formulas]\label{def-qpf} QPFs and their qubit variables $\mathit{qv}(\cdot)$ are inductively defined as follows:
\begin{enumerate}\item For any qubit variable $q$, $\mathbf{0}_q$ and $\mathbf{1}_q$ are QPFs, and $\mathit{qv}(\mathbf{0}_q)=\mathit{qv}(\mathbf{1}_q)=\{q\}$; 
\item If $A$ is a QPF and $\lambda$ is an expression for real numbers, then $\lambda A$ is a QPF, and $\mathit{qv}(\lambda A)=\mathit{qv}(A)$; 
\item If $A$ and $B$ are QPFs, and $\mathit{qv}(A)\cap\mathit{qv}(B)=\emptyset$, then $A\otimes B$ is a QPF, and $\mathit{qv}(A\otimes B)=\mathit{qv}(A)\cup\mathit{qv}(B)$;
\item If $A$ and $B$ are QPFs, then $A\ + B$  is a QPF, and $\mathit{qv}(A + B)=\mathit{qv}(A)\cup\mathit{qv}(B)$;
\item If $A$ is a QPF, $q$ is a qubit variable, $i,j\in\{0,1\}$ and $q\in\mathit{qv}(A)$, then $[i\rhd j]_q(A)$ is a QPF, and $\mathit{qv}([i\rhd j]_q(A))=\mathit{qv}(A)$; 
\item If $A$ is a QPF, $U\in\mathcal{G}$ is $k$-ary quantum gate symbol, $\overline{q}$ is a sequence of $k$ distinct qubit variables and $\overline{q}\subseteq \mathit{qv}(A)$, then $U[\overline{q}](A)$ is a QPF, and $\mathit{qv}(U[\overline{q}](A))=\mathit{qv}(A)$;
\item If $A$ is a QPF, $M=\{M_m\}\in\mathcal{M}$ is $k$-ary quantum measurement symbol, $\overline{q}$ is a sequence of $k$ distinct qubit variables and $\overline{q}\subseteq \mathit{qv}(A)$, then for each $m$, $M_m[\overline{q}](A)$ is a QPF, and $\mathit{qv}(M_m[\overline{q}](A))=\mathit{qv}(A)$. 
\end{enumerate}
\end{defn}

We write $\mathit{cv}(A)$ for the set of classical variables occurring in $A$. If $\mathit{cv}(A)=\emptyset$, then $A$ is called a closed QPF. For simplicity of presentation, we introduce the following abbreviations of QPFs:
\begin{align*}&I_q:=\mathbf{0}_q+\mathbf{1}_q;\qquad\ \ I_{\overline{q}}:=\bigotimes_{i=1}^n I_{q_i}\ \mbox{if}\ \overline{q}=q_1...q_n;\qquad \neg A:=I_{\mathit{qv}(A)}-A; \\ &-A:=(-1)A;\qquad A-B:=A+(-1)B;\qquad 0:=A-A. 
\end{align*}

The above definition can be viewed as the quantum counterpart of the syntax of Boolean expressions. Of course, the logical connectives for QPFs and those for Boolean expressions are different.  

Intuitively, Definition~\ref{def-qpf} provides a compositional language for building quantum predicates from elementary tests on individual qubits. The atomic formulas $0_q$ and $1_q$ represent tests for the computational-basis outcomes $0$ and $1$, respectively. Scalar multiplication and addition allow predicates to be weighted and combined, while the tensor product combines predicates on disjoint sets of qubits. The coefficient $\lambda$ is chosen to be an expression of real numbers because the space of Hermitian operators is a real vector space. The gate and measurement connectives describe the backward propagation of predicates through the corresponding quantum operations. The connective $[i\triangleright j]_q$ selects the diagonal block associated with basis value $j$ of qubit $q$ and places it at basis value $i$; these operations are useful for expressing the weakest preconditions of initialisation. Finally, $\mathit{qv}(A)$ records the qubit variables occurring in $A$, ensuring that these constructions are well formed. 

\subsection{Semantics}

To define the semantics of QPFs, we first fix a first-order structure for interpreting the expressions occurring in parameterised quantum gates and the coefficient expressions $\lambda$ in Definition \ref{def-qpf}(2). A classical state is then defined as a valuation $\sigma$ that assigns values to classical variables in this structure.

\begin{defn}\label{def-qpf-sem}The interpretations $\llbracket\cdot\rrbracket_\sigma$ of QPFs in a classical state $\sigma$ are inductively defined as follows:\begin{enumerate}\item $\llbracket \mathbf{0}_q\rrbracket=|0\rangle_q\langle 0|$ and $\llbracket \mathbf{1}_q\rrbracket_\sigma=|1\rangle_q\langle 1|$;
\item $\llbracket\lambda A\rrbracket_\sigma=\lambda \llbracket A\rrbracket_\sigma$;
\item $\llbracket A\otimes B\rrbracket_\sigma=\llbracket A\rrbracket_\sigma\otimes \llbracket B\rrbracket_\sigma$;
\item $\llbracket A + B\rrbracket_\sigma=\left(\llbracket A\rrbracket_\sigma\otimes I_{\mathit{qv}(B)\setminus\mathit{qv}(A)}\right)+ \left(I_{\mathit{qv}(A)\setminus\mathit{qv}(B)}\otimes \llbracket B\rrbracket_\sigma\right)$;
\item $\llbracket[i\rhd j]_q(A)\rrbracket_\sigma=|i\rangle_q\langle j|\llbracket A\rrbracket_\sigma|j\rangle_q\langle i|$; 
\item $\llbracket U[\overline{q}](A)\rrbracket_\sigma= \sigma(U)_{\overline{q}}^\dag \llbracket A\rrbracket_\sigma \sigma(U)_{\overline{q}}$, where $\sigma(U)_{\overline{q}}$ denotes the unitary operator acting on qubits $\overline{q}$, obtained by instantiating the classical variables in the quantum gate $U$ with their values under the classical state $\sigma$;
\item $\llbracket M_m[\overline{q}](A)\rrbracket_\sigma= (M_m)_{\overline{q}}^\dag \llbracket A\rrbracket_\sigma (M_m)_{\overline{q}}$, where $(M_m)_{\overline{q}}$ stands for the measurement operator $M_m$ acting on qubits $\overline{q}$. 
\end{enumerate}\end{defn}

Clauses (1) to (4) in the above definition are straightforward. To understand clauses (5) to (7), however, one needs to distinguish between the Schr\"{o}dinger  and Heisenberg pictures, which provide two equivalent descriptions of the time evolution of quantum systems. In the Schr\"{o}dinger picture, quantum states evolve forward in time while observables remain fixed. The denotational semantics of a quantum program is defined in this picture. By contrast, in the Heisenberg picture, observables evolve backward in time while quantum states remain fixed. The Heisenberg evolution of a quantum program is modelled by the dual of its denotational semantics. The semantics of QPFs naturally adopts the Heisenberg picture, in which quantum predicates are viewed as observables.

It is clear that $\llbracket A\rrbracket_\sigma$ depends only on the restriction of $\sigma$ on $\mathit{cv}(A)$. In particular, if $A$ is a closed QPF, then $\llbracket A\rrbracket_\sigma$ is independent of $\sigma$. In this case, we simply write $\llbracket A\rrbracket$ for $\llbracket A\rrbracket_\sigma$. We also often omit $\sigma$ even when $A$ is not a closed QPF, provided that $\sigma$ is either irrelevant or clear from the context.

\subsection{An Illustrative Example}
The following simple example illustrates the above definitions.
\begin{example}[Quantum predicate formulas in action]\label{exam-qpf}
Let $q,r$ be distinct qubit variables. Interpret $H$ as the Hadamard
gate, $T$ as $\operatorname{diag}(1,e^{i\pi/4})$, and
$\mathrm{CNOT}[q,r]$ as the controlled-NOT gate with control
$q$ and target $r$. Whenever matrices are displayed, the tensor factors
are ordered as $q,r$. We use $I_q=0_q+1_q$ and
$I_{qr}=I_q\otimes I_r$ as abbreviations.

(1) \textit{A change of basis and a signed predicate}: Clause~(6)
of Definition \ref{def-qpf-sem} gives
\begin{align*}
 \llbracket H[q](0_q)\rrbracket 
 &=H^\dagger|0\rangle_q\langle0|H
   =|+\rangle_q\langle+|
   =\frac12\begin{pmatrix}1&1\\1&1\end{pmatrix},\\
 \llbracket  H[q](1_q)\rrbracket 
 &=H^\dagger|1\rangle_q\langle1|H
   =|-\rangle_q\langle-|
   =\frac12\begin{pmatrix}1&-1\\-1&1\end{pmatrix} 
\end{align*} where $|\pm\rangle=(|0\rangle\pm|1\rangle)/\sqrt2$. 
Consequently, the QPF $X_q:=H[q](0_q-1_q)$ 
denotes the Pauli operator
$$
 \llbracket X_q\rrbracket 
 =|+\rangle_q\langle+|-|-\rangle_q\langle-|
 =\begin{pmatrix}0&1\\1&0\end{pmatrix}.
$$ Note that $X_q$ is Hermitian but is not an effect: its eigenvalues are
$1$ and $-1$. This illustrates why signed QPFs are useful when
representing differences of assertions. Moreover, we have: $$\llbracket T[q](H[q](0_q))\rrbracket=T^\dagger|+\rangle_q\langle+|T
 =|\chi\rangle_q\langle\chi|$$ where 
 $|\chi\rangle=\frac{|0\rangle+e^{-i\pi/4}|1\rangle}{\sqrt2}.$
 
(2) \textit{Tensor product and addition}: 
The QPF $0_q\otimes1_r$ denotes the projector
$|01\rangle\langle01|$. Addition first extends each
operand to the joint Hilbert space:
\begin{align*}
 \llbracket 0_q+1_r\rrbracket 
 &=|0\rangle_q\langle0|\otimes I_r
   +I_q\otimes|1\rangle_r\langle1| =\operatorname{diag}(1,2,0,1).
\end{align*}
Therefore, addition does not preserve the interval
$[0,I]$ of effects.

(3) \textit{An entangled predicate}: 
Define $E_{qr}:=\mathrm{CNOT}[q,r]\bigl(H[q](0_q)\otimes0_r\bigr)$. 
Writing $C$ for the matrix of $\mathrm{CNOT}[q,r]$, we have $C|+0\rangle=|\Phi^+\rangle:=\frac{|00\rangle+|11\rangle}{\sqrt2}.$ 
Hence, 
\begin{align*}
 \llbracket E_{qr}\rrbracket 
 &=C^\dagger\bigl(|+\rangle_q\langle+|
                    \otimes|0\rangle_r\langle0|\bigr)C
 =|\Phi^+\rangle\langle\Phi^+|
   =\frac12\begin{pmatrix}
     1&0&0&1\\0&0&0&0\\0&0&0&0\\1&0&0&1
   \end{pmatrix}.
\end{align*}
The QPF $E_{qr}$ thus denotes an entangled rank-one projector,
although its atomic predicates refer to individual qubits.

To see the Heisenberg interpretation explicitly, consider the program
$P:=H[q];\mathrm{CNOT}[q,r]$. Its semantics is the unitary matrix $\llbracket P\rrbracket=C(H\otimes I_r)$. Pulling the postcondition $E_{qr}$ backwards
through the program gives
\begin{align*}
 \llbracket H[q]\bigl(\mathrm{CNOT}[q,r](E_{qr})\bigr)\rrbracket 
 &=(H\otimes I_r)^\dagger C^\dagger
      \llbracket E_{qr}\rrbracket C(H\otimes I_r)=|00\rangle\langle00|
   =\llbracket 0_q\otimes0_r\rrbracket.
\end{align*}
Thus, the QHL rules establish the correctness: 
$$\models \left\{0_q\otimes0_r\right\}\;
 P\;
 \left\{E_{qr}\right\}.$$ 
Here, the innermost connective pulls back through the last program
instruction, as required for backward reasoning.

(4) \textit{Measurement branches and initialisation}: 
Let $M=\{M_0,M_1\}$ be the computational-basis measurement on $q$,
with $M_i=|i\rangle_q\langle i|$ for $i=0,1$. Then
\begin{align*}
 \llbracket M_0[q](E_{qr})\rrbracket=\frac12|00\rangle\langle00|,\qquad
 \llbracket M_1[q](E_{qr})\rrbracket=\frac12|11\rangle\langle11|.
\end{align*}
The branch output on the right is unnormalised, so these expressions
include the probability of outcome $i$. It is not the expectation
conditioned on that outcome. Summing the two branch formulas gives
$$ \llbracket M_0[q](E_{qr})+M_1[q](E_{qr})\rrbracket 
 =\frac12\bigl(|00\rangle\langle00|+|11\rangle\langle11|\bigr),$$ 
which has no off-diagonal coherence between $|00\rangle$ and $|11\rangle$.

The basis transfer connective in clause~(5) of Definition \ref{def-qpf-sem} gives, for $i=0,1$,
$$
 \llbracket [i\mathbin{\triangleright}0]_q(E_{qr})\rrbracket 
 =(|i\rangle_q\langle0|\otimes I_r)
       \llbracket E_{qr}\rrbracket
       (|0\rangle_q\langle i|\otimes I_r)
 =\frac12|i0\rangle\langle i0|.
$$ 
Consequently, the QPF $R_{qr}:=[0\mathbin{\triangleright}0]_q(E_{qr})
        +[1\mathbin{\triangleright}0]_q(E_{qr})$ 
satisfies
$$\llbracket R_{qr}\rrbracket=\frac12 I_q\otimes|0\rangle_r\langle0|.$$ 
This is exactly the weakest precondition for initialising $q$ to
$|0\rangle$ with postcondition $E_{qr}$. Thus the initialisation axiom (Ax.In) of QHL yields the correctness: 
$$\models \{R_{qr}\}\;q:=|0\rangle\;\{E_{qr}\}.$$\end{example}

The following lemma further shows that the semantics of QPFs is well defined.
\begin{lem}\label{lem-hem}For any QPF $A$, $\llbracket A\rrbracket$ is a Hermitian operator on $\hs_{\mathit{qv}(A)}=\bigotimes_{q\in\mathit{qv}(A)}$, where $\hs_q$ stands for the Hilbert space of qubit variable $q$. 
\end{lem}
\begin{proof} Routine by induction on the structure of $A$. 
\end{proof}

With this semantics of QPFs in mind, it is easy to see that the preconditions and postconditions appearing in the proof rules of QHL in Figure~\ref{fig QProof} can be expressed conveniently using the syntax of QPFs. Furthermore, given a (approximately) universal set $\mathcal{U}$ of basic quantum gates, if the coefficient expressions $\lambda$ can represent arbitrarily close approximations to any real number, then we can prove the functional completeness of QPFs defined over $\mathcal{U}$: for any positive integer $n$, for any $2^n\times 2^n$ Hermitian matrix $H$ and for any $\epsilon>0$, there is a QPF $A$ over $n$ qubits such that $\|\llbracket A\rrbracket - H\|_2<\epsilon$, where $\|\cdot\|_2$ stands for the spectral norm. 

\section{Entailment and Equivalence of Quantum Predicates}\label{sec-rules}

The syntax of QPFs introduced in the previous section provides a vehicle for the symbolic transformation and reasoning of quantum predicates, much as classical logical formulas enable symbolic manipulation in classical logic. In this section, we develop a collection of logical laws for reasoning about the entailment and equivalence of QPFs, thereby making the symbolic transformation and reasoning of quantum predicates possible.

\subsection{Definitions}
First, let us formally define the notions of entailment and equivalence for QPFs. 
\begin{defn}Let $A$ and $B$ be two QPFs. Then: \begin{enumerate}
\item $A$ is positive, written $\models A$, if for any classical state $\sigma$, $\llbracket A\rrbracket_\sigma$ is a positive operator; that is, $\llbracket A\rrbracket_\sigma\sqsupseteq 0$, or equivalently, $\langle\psi|\llbracket A\rrbracket_\sigma|\psi\rangle\geq 0$ for any $|\psi\rangle\in\hs_{\mathit{qv}(A)}$. 
\item $A$ entails $B$, written $A\Rightarrow B$, if $\models B-A$
\item $A$ and $B$ are equivalent, written $A\equiv B$, if $A\Rightarrow B$ and $B\Rightarrow A$. 
\end{enumerate}
\end{defn}

It should be noted that since $\mathit{qv}(A)\neq\mathit{qv}(B)$ is possible,
$\llbracket A\rrbracket_\sigma$ and $\llbracket B\rrbracket_\sigma$ may act on different
spaces, and thus $A\Rightarrow B$ does not directly mean that 
$\llbracket A\rrbracket_\sigma\sqsubseteq\llbracket B\rrbracket_\sigma$ for every $\sigma$.
Instead, by Definition~\ref{def-qpf-sem} (2) and (4), $$A\Rightarrow B\ \mbox{iff}\ 
\llbracket A\rrbracket_\sigma\otimes I_{\mathit{qv}(B)\setminus\mathit{qv}(A)}
\sqsubseteq
\llbracket B\rrbracket_\sigma\otimes I_{\mathit{qv}(A)\setminus\mathit{qv}(B)}\ \mbox{for every}\ \sigma.$$ 
For any $Q\subseteq Q^\prime$ and any operator $H$ on $\hs_Q$, we write
$H\uparrow Q^\prime=H\otimes I_{Q^\prime\setminus Q}$, Then: $$A\Rightarrow B\ \mbox{iff}\ 
\llbracket A\rrbracket_\sigma\uparrow(\mathit{qv}(A)\cup\mathit{qv}(B))
\sqsubseteq
\llbracket B\rrbracket_\sigma\uparrow(\mathit{qv}(A)\cup\mathit{qv}(B))\ \mbox{for every}\ \sigma.$$ 
Consequently, $$A\equiv B\ \mbox{iff}\ 
\llbracket A\rrbracket_\sigma\uparrow(\mathit{qv}(A)\cup\mathit{qv}(B))
=
\llbracket B\rrbracket_\sigma\uparrow(\mathit{qv}(A)\cup\mathit{qv}(B))\ \mbox{for every}\ \sigma.$$

If both $A$ and $B$ are closed, then $sigma$'s in the above definition and discussion can be removed. 

\subsection{Logical Laws for Quantum Predicates}

Since entailment and equivalence of QPFs are defined in terms of positivity, we first present a series of logical laws for reasoning about the positivity of QPFs, which can then be used to derive laws governing entailment and equivalence.

\begin{prop}[Laws for Positivity]\label{laws-pos} \begin{align*}&(\mbox{Basic proof certificates})\ \ \models 0,\ \models\mathbf{0}_q,\ \models\mathbf{1}_q.\ \mbox{If}\ q\notin \mathit{qv}(A_0)\cup\mathit{qv}(A_1)\ \mbox{then}:\\ 
&\qquad\qquad\qquad\qquad\quad \models 0_q\otimes A_0+1_q\otimes A_1\ \mbox{iff}\ 
 (\models A_0\ \text{and}\ \models A_1);\\ 
&(\mbox{Modus Ponens})\ \ \frac{\models A\quad A\Rightarrow B}{\models B};\qquad\quad\ \ \ \ \ (\mbox{Modus Tollens})\ \ \frac{A\Rightarrow B\quad \mbox{not}\ (\models B)}{\mbox{not}\ (\models A)};\\ &(\cdot\mbox{-Intro})\ \ \frac{\lambda\geq 0\quad\ \models A}{\models\lambda A};\qquad\qquad\qquad\quad\ \ (+\mbox{-Intro})\ \ \frac{\models A\quad \models B}{\models A+ B};\\ &(\otimes\mbox{-Intro})\ \ \frac{\models A\quad \models B}{\models A\otimes B};\qquad 
\qquad\qquad\quad\ \ \ \ (\rhd\mbox{-Intro})\ \ \frac{\models A}{\models [i\rhd j]_q(A)}; 
\end{align*}
\begin{align*} &(U\mbox{-Intro})\ \ \frac{\models A}{\models U[\overline{q}](A)};\qquad\qquad\qquad\qquad\ (M\mbox{-Intro})\ \ \frac{\models A}{\models M_m[\overline{q}](A)};\\ &(\cdot\mbox{-Elim})\ \ \frac{\lambda>0\quad\ \models \lambda A}{\models A};\qquad\qquad\qquad\quad\ \ (U\mbox{-Elim})\ \ \frac{\models U[\overline{q}](A)}{\models A}; 
\\ &(\otimes\mbox{-Elim})\ \ \frac{\models A\otimes B\quad \mbox{not}\ (A\equiv 0)\quad \mbox{not}\ (B\equiv 0)}{(\models A\ \wedge\models B)\vee(\models -A\ \wedge\models -B)}. 
\end{align*}
\end{prop}
\begin{proof} Easy by definition. 
\end{proof}

The next proposition presents a series of logical laws for reasoning about the entailment of QPFs. It is worth noting that many of these laws are similar to the corresponding laws for the implication in classical logic. 

\begin{prop}[Laws for Entailment]\label{laws-entails}\begin{enumerate}\item Basic proof certificates: $0 \Rightarrow0_q\Rightarrow I_q,\ 0\Rightarrow1_q\Rightarrow I_q.$ 
If $q\notin \mathit{qv}(A_i)\cup\mathit{qv}(B_i)$ $(i=0,1)$, then 
 $$0_q\otimes A_0+1_q\otimes A_1
       \Rightarrow0_q\otimes B_0+1_q\otimes B_1\ \mbox{iff}\ (A_0\Rightarrow B_0\ \text{and}\ A_1\Rightarrow B_1).$$

\item Reflexivity, antisymmetry and transitivity:
$$(\mbox{Ref})\ \ \ A\Rightarrow A;\qquad (\mbox{Antisym})\ \ \frac{A\Rightarrow B\quad B\Rightarrow A}{A=B};\qquad (\mbox{Trans})\ \ \frac{A\Rightarrow B\qquad B\Rightarrow C}{A\Rightarrow C}.$$
\item Increasing laws: 
$$(\mbox{L-Inc})\ \ \frac{\models B}{A\Rightarrow A+B};\qquad (\mbox{R-Inc})\ \ \frac{\models A}{B\Rightarrow A+B}.$$
\item Entailment is reversed by negation and preserved by the other logical connective: \begin{align*}&(\neg\mbox{-Pre})\ \ \frac{A\Rightarrow B}{\neg B \Rightarrow \neg A};\qquad\qquad\ \ \ (\neg\mbox{-Rev})\ \ \frac{\neg A\Rightarrow \neg B}{ B \Rightarrow A};\\ &(\cdot \mbox{-Pre})\ \ \frac{\lambda\geq 0\quad A\Rightarrow B}{\lambda A \Rightarrow \lambda B};\qquad\ \ \ \ \ \frac{\lambda\leq 0\quad A\Rightarrow B}{\lambda B \Rightarrow \lambda A};\\ &(\cdot\mbox{-Rev})\ \ \frac{\lambda>0\quad \lambda A\Rightarrow\lambda B}{A\Rightarrow B};\qquad \frac{\lambda<0\quad \lambda A\Rightarrow\lambda B}{B\Rightarrow A};\\ &(+\mbox{-Pre})\ \ \frac{A\Rightarrow B}{A+C \Rightarrow B+C};\qquad\ \ \ \ \frac{A\Rightarrow B}{C+A\Rightarrow C+B}; 
\end{align*}

\begin{align*} &(+\mbox{-Rev})\ \ \frac{A+C\Rightarrow B+C}{A \Rightarrow B};\qquad\ \ \ \ \frac{C+A\Rightarrow C+B}{A\Rightarrow B};\\ 
&(\otimes\mbox{-Pre})\ \ \frac{\models C\quad A\Rightarrow B}{A\otimes C\Rightarrow B\otimes C};\qquad\ \ \ \ \frac{\models C\quad A\Rightarrow B}{C\otimes A\Rightarrow C\otimes B};
\\ &(\otimes\mbox{-Rev})\ \ \frac{A\otimes C\Rightarrow B\otimes C\quad \neg C\equiv 0\quad \neg A\equiv B}{(A\Rightarrow B\wedge\models C)\vee (B\Rightarrow A\wedge\models -C)};\\ &\qquad\quad\ \ \ \frac{C\otimes A\Rightarrow C\otimes B\quad \mbox{not}\ (C\equiv 0)\quad \mbox{not}\ (A\equiv B)}{(A\Rightarrow B\wedge\models C)\vee (B\Rightarrow A\wedge\models -C)}; 
\\  
&(U\mbox{-Pre})\ \ \frac{A\Rightarrow B}{U[\overline{q}](A) \Rightarrow U[\overline{q}](B)};\qquad\qquad\ (U\mbox{-Rev})\ \ \frac{U[\overline{q}](A)\Rightarrow U[\overline{q}](B)}{A \Rightarrow B};\\
&(\rhd\mbox{-Pre})\ \ \frac{A\Rightarrow B}{[i\rhd j]_q(A)\Rightarrow [i\rhd j]_q(B)};\qquad\ (M\mbox{-Pre})\ \ \frac{A\Rightarrow B}{M_m[\overline{q}](A) \Rightarrow M_m[\overline{q}](B)}. 
\end{align*}\end{enumerate}
\end{prop}

Some laws for equational reasoning about QPFs are collected in the following proposition. 

\begin{prop}[Laws for Equivalence]\label{laws-eq}\begin{enumerate}\item (Basic laws) \begin{align*}&A+0 \equiv A,\quad A-A\equiv 0,\quad 1A\equiv A,\quad 0A\equiv 0;\\ &\lambda(\mu A)\equiv(\lambda\mu)A,\quad (\lambda+\mu)A \equiv\lambda A+\mu A;\\ &\mbox{(Commutativity)}\ A+B\equiv B+A,\quad A\otimes B=B\otimes A; \\ &\mbox{(Associativity)}\ (A+B)+C\equiv A+(B+C);\quad (A\otimes B)\otimes C\equiv A\otimes (B\otimes C);\\ 
&(\rhd\mbox{-Transitivity})\ [i\rhd j]_q([j\rhd k]_q(A))=[i\rhd k]_q(A).
\end{align*}

\item (Identity laws) \begin{align*}& (\mbox{Iden})\ \ I_{\overline{q}_1}\otimes I_{\overline{q}_2}\equiv I_{\overline{q}_1\cup\overline{q}_2};\qquad (\neg\mbox{-Id})\ \ A+\neg A\equiv I_{\mathit{qv}(A)};\\ &(U\mbox{-Id})\ \ U[\overline{q}](I_{\overline{q}})\equiv I_{\overline{q}};\qquad\ \ \ \ (M\mbox{-Id})\ \ \sum_m M_m[\overline{q}](I_{\overline{q}})\equiv I_{\overline{q}}.\end{align*} 
\item (Negation laws) \begin{align*}&(\mbox{Double-Neg})\ \ \neg\neg A\equiv A; \qquad\ \ \quad\qquad (\cdot\mbox{-Neg})\ \ \neg(\lambda A)\equiv (1-\lambda)I+\lambda(\neg A);\\ 
&(U\mbox{-Neg})\ \ \neg U[\overline{q}](A)\equiv U[\overline{q}](\neg A);\qquad (+\mbox{-Neg})\ \ \ \neg (A+B)=\neg A+\neg B-I;\\
&(\otimes\mbox{-Neg})\ \ \neg (A\otimes B)\equiv \neg B+(\neg A\otimes B)\equiv \neg A+(A\otimes\neg B);\\ &
(M\mbox{-Neg})\ \ \neg M_m[\overline{q}](A)\equiv\sum_{m^\prime\neq m}M_{m^\prime}[\overline{q}](I_{\mathit{qv}(A)})+M_m[\overline{q}](\neg A);\\
&(\rhd\mbox{-Neg})\ \ \neg[i\rhd j]_q(A)\equiv \neg\mathbf{i}_q+[i\rhd j]_q(\neg A)\ \mbox{where}\ \mathbf{i}_q\ \mbox{stands for the appropriate}\\ &\qquad\qquad \mbox{atomic projectors}\ \mathbf{0}_q\ \mbox{or}\ \mathbf{1}_q.
\end{align*}

\item (Distributivity)\begin{align*}&(\cdot/\otimes\mbox{-Dis})\ \ \lambda(A\otimes B)\equiv(\lambda A)\otimes B\equiv A\otimes(\lambda B);\quad (\cdot/+\mbox{-Dis})\ \ \lambda(A+B)\equiv\lambda A+\lambda B;\\ 
&(\otimes/+\mbox{-Dis})\ \ (\lambda A+\mu B)\otimes C\equiv \lambda(A\otimes C)+\mu(B\otimes C);\quad C\otimes (\lambda A+\mu B)\equiv \lambda(C\otimes A)+\mu (C\otimes B);\\  
&(\otimes/\rhd\mbox{-Dis})\ \ [i\rhd j]_q(A)\otimes B=[i\rhd j]_q(A\otimes B);\quad A\otimes [i\rhd j]_q(B)=[i\rhd j]_q(A\otimes B);\end{align*}
\begin{align*} 
&(\Phi/+\mbox{-Dis})\ \ \Phi(\lambda A+\mu B)
 \equiv\lambda\Phi(A)+\mu\Phi(B)\ \mbox{for any unary constructor}\ \Phi\ \mbox{among}\\ &\qquad\qquad\quad U[\bar q], M_m[\bar q]\ 
\mbox{and}\ [i\triangleright j]_q,\\ 
&(U/\otimes\mbox{-Dis})\ \ U[\overline{q}](A\otimes B)\equiv\begin{cases}U[\overline{q}](A)\otimes B\ \mbox{if}\ \overline{q}\subseteq\mathit{qv}(A),\\ 
A\otimes U[\overline{q}](B)\ \mbox{if}\ \overline{q}\subseteq\mathit{qv}(B);
\end{cases}\ \mbox{The same law holds for} M_m.\end{align*} 
\item Equivalence is preserved by all logical connectives. 
\end{enumerate}\end{prop}

For readability, the proofs of the above three propositions are deferred to Appendix \ref{proof-laws-pos}. It is interesting to note that several laws may be combined into a single law; for example, the negation laws (U-Neg), (M-Neg) and ($\rhd$-Neg) are all special cases of the law: for every eal-linear map $\Phi$, \begin{equation*}
 \neg\Phi(A)\equiv\bigl(I-\Phi(I)\bigr)+\Phi(\neg A).
 \end{equation*}  
We can also derive more sophisticated laws from the laws presented in the above propositions. For example, it follows from the laws ($\cdot$-Pre) and (+-Pre) in Proposition \ref{laws-entails} that \begin{equation*}
 \frac{A_k\Rightarrow B_k
       \qquad\lambda_k\geq0\ (1\leq k\leq n)}
      {\displaystyle\sum_k\lambda_kA_k
                \Rightarrow\sum_k\lambda_kB_k}.
\end{equation*}
Combine this rule with (M-Pre) yields: 
$$\frac{A_m\Rightarrow B_m\quad\text{for every }m}
      {\displaystyle\sum_mM_m[\bar q](A_m)
                 \Rightarrow\sum_mM_m[\bar q](B_m)}$$ which allows branch-dependent assertions for if-statements. We can further expand the syntax of QPFs so that it can express all matrices (not only Hermitian matrices) and include other matrix constants (e.g. $\mathbf{0}^+_q$ for $|1\rangle_q\langle 0|$ and $\mathbf{1}^-_q$ for $|0\rangle_q\langle 1|$) and operations as connectives (e.g. $^T$ (transpose, $^\ast$ (conjugate), $^\dag$ (transpose and conjugate), $^{-1}$ (inverse), $\sqrt{\cdot}$ (square root)). Then more laws for reasoning about the positivity, entailment and equivalence of QPFs can be derived.
                 
 \subsection{Normal Forms of Quantum Predicates}\label{sec-normal-form}

By the associativity, we can write $\sum_{i=1}^nA_i$ for the long summation $A_1+A_2+...+A_n$ and $\bigotimes_{i=1}^nA_i$ for the long tensor product $A_1\otimes A_2\otimes ...\otimes A_n$. Furthermore, we introduce a normal form of QPFs: 

\begin{defn}[Additive Normal Forms]\begin{enumerate}
\item Nomials are QPFs generated from atomic quantum predicates $\mathbf{0}_q$'s and $\mathbf{1}_q$'s only using logical connectives $[i\rhd j]_q, \otimes,U[\overline{q}](\cdot)$ and $M_m[\overline{q}](\cdot)$. 
\item  An additive normal form is a QPF of the form \begin{equation}\label{eq-adn}N= \sum_{i=1}^n \lambda_i N_i,\end{equation} where $n\geq 1$, each $N_i$ is a nomial, and each $\lambda_i$ is an expression of real numbers.  
 \end{enumerate}\end{defn}
 
 As an application of the equivalence laws in Proposition \ref{laws-eq}, we have: 

\begin{thm}\label{thm-normal-form} Each QPF $A$ is equivalent to an additive normal form $N$: $A\equiv N$. In particular, if $A$ is closed, then all coefficients $\lambda_i$ in (\ref{eq-adn}) are real numbers, and all nomials $N_i$ do not contain any classical variables.   
\end{thm}
\begin{proof} This theorem can be proved by induction on the structure of $A$. Indeed, an algorithm for transforming QPFs into their additive normal form is given in Appendix \ref{app-normal-form}.\end{proof}

\subsection{Illustrative Examples}

In this subsection, we present a series of simple examples to illustrate the applications of the laws developed in this section.

\begin{exam}[An entangled assertion entails a parity assertion] For two qubits $q,r$, we define the QPFs: 
\[
 P_{ab}:=\mathbf{a}_q\otimes \mathbf{b}_r,\quad
 E_+:=\mbox{CNOT}[q,r]\bigl(H[q](\mathbf{0}_q)\otimes \mathbf{0}_r\bigr),\quad
 E_-:=\mbox{CNOT}[q,r]\bigl(H[q](\mathbf{1}_q)\otimes\mathbf{0}_r\bigr).
\]
Here, $a,b\in\{0,1\}$ denote the corresponding atomic projectors.
Their semantics are
\[
 \llbracket P_{ab}\rrbracket =|ab\rangle\langle ab|,\qquad
 \llbracket E_\pm\rrbracket =|\Phi^\pm\rangle\langle\Phi^\pm|,\qquad
 |\Phi^\pm\rangle=\frac{|00\rangle\pm |11\rangle}{\sqrt2}.
\]
Let the QPF $D:=P_{00}+P_{11}$ express that the computational-basis values
of the two qubits agree. Using only our laws for linearity, tensor distributivity,
unitality, and the basis action of CNOT, we can derive: 
\begin{align*}
 E_++E_-
 &\equiv\mbox{CNOT}[q,r]\bigl((H[q](\mathbf{0}_q)+H[q](\mathbf{1}_q))\otimes\mathbf{0}_r\bigr)\\
 &\equiv\mbox{CNOT}[q,r]\bigl(H[q](I_q)\otimes\mathbf{0}_r\bigr)\\
 &\equiv\mbox{CNOT}[q,r](I_q\otimes\mathbf{0}_r)\\
 &\equiv\mbox{CNOT}[q,r](P_{00}+P_{10})\\
 &\equiv P_{00}+P_{11}=D.
\end{align*}
Thus, $D-E_+\equiv E_-$ and $D-E_-\equiv E_+$. Furthermore, the positivity of the
nomials $E_\pm$ gives
\begin{equation}
 E_+\Rightarrow D,\qquad E_-\Rightarrow D.
 \label{eq:bell-parity}
\end{equation}
Similarly, $I-D\equiv P_{01}+P_{10}$ is positive, so $D\Rightarrow I$. In this example, using the laws developed in this section, we prove a property of an entangled predicate $D$ without expanding any
four-by-four matrix.\end{exam}

\begin{exam}[Verifying measurement followed by classical correction] Let $M_i=|i\rangle\langle i|$ be the computational-basis measurement of $q$,
and let $X$ be the bit-flip gate on $r$. Consider the terminating program
\[
 P:=\mathbf{if}\ (\square i\in\{0,1\}\cdot
       M[q]=i\to P_i)\ \mathbf{fi},
 \qquad P_0=\mathbf{skip},\quad P_1=X[r].
\]
 Let the postcondition QPF 
$B:=I_q\otimes\mathbf{0}_r$ denote that $r$ is zero while leaving $q$
unconstrained. A backward reasoning yields the weakest precondition
\begin{align*}
 \operatorname{wp}(P)(B)
 &\equiv M_0[q](B)+M_1[q](X[r](B))\\
 &\equiv M_0[q](I_q\otimes\mathbf{0}_r)
                  +M_1[q](I_q\otimes\mathbf{1}_r)\\
 &\equiv\mathbf{0}_q\otimes\mathbf{0}_r+\mathbf{1}_q\otimes\mathbf{1}_r\\
 &=D.
\end{align*}
Our branch frame laws retain the outcome projector on $q$ rather than
discarding its probability weight. Then the QHL conditional rule proves
$\{D\}\,P\,\{B\}$, and equation~\eqref{eq:bell-parity} plus the consequence rule in QHL 
then proves
\begin{equation}
\models \{E_+\}\;P\;\{I_q\otimes0_r\}.
 \label{eq:measurement-correction}
\end{equation}
The Hoare triple (\ref{eq:measurement-correction}) means that for a Bell-pair input, the measurement produces matching outcomes on the
two qubits; flipping $r$ precisely in the branch with outcome one makes
$r$ zero. In this example, we establish the Hoare triple by using our logical laws for QPFs rather than expanding matrices.\end{exam}

\begin{exam}[Measurement normalization does not preserve every predicate] Let QPF scheme: $$\Delta_q(A):=M_0[q](A)+M_1[q](A).$$ First, for $i=0,1$, we have
$M_i[q](H[q](\mathbf{0}_q))\equiv\tfrac12 \mathbf{i}_q$. Consequently,
\begin{align*}
 M_i[q](E_+)
 &\equiv\mbox{CNOT}[q,r]\bigl(M_i[q](H[q](\mathbf{0}_q))\otimes\mathbf{0}_r\bigr)\\
 &\equiv\tfrac12\mbox{CNOT}[q,r](\mathbf{i}_q\otimes\mathbf{0}_r)\\
 &\equiv\tfrac12P_{ii}.
\end{align*}
Then it follows that $\Delta_q(E_+)\equiv\tfrac12(P_{00}+P_{11})=\tfrac12D$ and $\Delta_q(I)\equiv I.$ This example indicates that our law ($\Phi/+$-Dis) for measurement operator $\Phi$ cannot be
strengthened to $\Delta_q(A)\equiv A$ for arbitrary $A$. Indeed, neither $\Delta_q(A)\Rightarrow A$ nor $A\Rightarrow \Delta_q(A)$ is true as shown by  
 \[
 \langle\Phi^+|\llbracket E_+-\Delta_q(E_+)\rrbracket|\Phi^+\rangle=\frac12,
 \qquad
 \langle\Phi^-|\llbracket \Delta_q(E_+)-E_+\rrbracket|\Phi^-\rangle=\frac12.
\]\end{exam}
 
\begin{exam}[Reducing a large VC by cancellation and case splitting] Let $s$ be a flag qubit distinct from $q,r$. Let $F$ be any nonzero effect
on a disjoint register $R$, which may contain arbitrarily many qubits
and may itself describe an entangled property. Consider the VC: 
\begin{equation}
 \bigl(\mathbf{0}_s\otimes E_++\mathbf{1}_s\otimes E_-\bigr)\otimes F
 \ \Rightarrow\ 
 (I_s\otimes D)\otimes F.
 \label{eq:large-vc}
\end{equation}
To prove it, we can use the positive tensor cancellation law to remove $F$. Then the block-diagonal case law 
futher reduces the VC to $E_+\Rightarrow D$ and $E_-\Rightarrow D$, already
proved in equation~\eqref{eq:bell-parity}. 
This derivation never constructs the full matrix on the $|R|+3$ qubits.\end{exam}

\begin{exam}[Signed normalization can reveal a positive certificate] This small example shows why coefficients should be collected before
attempting positivity:
\begin{align*}
 A&:=H[q](\mathbf{0}_q)+H[q](\mathbf{1}_q)-\mathbf{0}_q\\
  &\equiv H[q](\mathbf{0}_q+\mathbf{1}_q)-\mathbf{0}_q\\
  &\equiv I_q-\mathbf{0}_q\equiv\mathbf{1}_q.
\end{align*}
Hence, it holds that $\models A$.\end{exam}

Through the above examples, we observe that incorporating the logical laws for QPFs developed in this section (as well as those presented in Appendix \ref{more-laws}) into the backend of a QHL theorem prover can significantly improve the efficiency of symbolic reasoning of quantum predicates and, consequently, the verification of quantum programs.

\section{Defining Quantum SAT and SMT}\label{sec-sat}

As pointed out in Observations 1 and 2 in Section \ref{sec-qvc}, checking a verification condition (VC) $A\sqsubseteq B$ (respectively, $\Sigma\models A\sqsubseteq B$) can be reduced to the satisfiability problem for $C=B-A$ (respectively, the satisfiability problem modulo the theory $\Sigma$). However, the notions of SAT and SMT introduced in Definitions \ref{def-sat-w} and \ref{def-sat-p} were formulated at the semantic level in terms of a Hermitian matrix $C$. In the preceding two sections, we formally defined the syntax of quantum predicates and developed a series of logical laws for their symbolic manipulation and reasoning. In particular, when predicates $A$ and $B$ are represented as QPFs, their difference $C=B-A$ can be symbolically simplified or transformed into a suitable normal form using these laws. Building on these foundations, we are now ready to reformulate the notions of SAT and SMT for $C$ at the syntactic level.

\subsection{Quantum SAT}\label{sec-nvar}

Let us start from defining the notion of satisfiability for closed QPFs. 

\begin{defn}Let $C$ be a closed QPF, $\rho$ an density operator  on a Hilbert space $\hs_V$ with $V\supseteq\mathit{qv}(C)$, and $\mu$ a real number. Then:\begin{enumerate}\item We say that $\rho$ satisfies $C$ to the degree of $\mu$, written $\rho\models_\mu V$, if $\tr(\llbracket C\rrbracket\otimes I_{V\setminus\mathit{qv}(C)})\rho)\geq\mu$. 
\item If the inequality $\geq$ is replaced by $>$, then we say that $\rho$ strongly satisfies $C$ to the degree of $\mu$ and write $\rho\models_{\mu+} C$. 
\end{enumerate}
\end{defn}

In particular, we write $\rho\models C$ for $\rho\models_0 C$, and $\rho\models_+ C$ for $\rho\models_{0+}C$. As in classical logic, the satisfaction relation introduced in the above definition can be used to characterise the logical entailment and equivalence of QPFs. 

\begin{lem}\begin{enumerate}\item $\models C$ iff $\rho\models C$ for every $\rho$.
\item The following statements are equivalent: \begin{enumerate}\item $A\Rightarrow B$ (respectively, $A\equiv B$); \item for any $\rho$ and $\mu$, $\rho\models_\mu A$ implies (respectively, iff) $\rho\models_\mu B$;
\item for any $\rho$ and $\mu$, $\rho\models_{\mu+} A$ implies (respectively, iff) $\rho\models_{\mu+} B$.
\end{enumerate}\end{enumerate}
\end{lem}
\begin{proof}Routine by definition.\end{proof}

Now we are ready to define the SAT problem for closed QPFs.

\begin{defn}\label{def-sat}A closed QPF $C$ is satisfiable if there exists some $\rho\models_+ C$; that is, $\tr(\llbracket C\rrbracket\rho)>0$. In this case, $\rho$ is called a satisfying state for $C$. 
\end{defn}

Obviously, the above definition is a syntactic variant of Definition \ref{def-sat-w}(2).     

\begin{example}[Satisfiable predicates requiring an entangled witness] Consider the signed QPF: $$D_{qr}:=E_{qr}-\frac12 I_{qr}$$ where $E_{qr}:=\mathrm{CNOT}[q,r]\bigl(H[q](0_q)\otimes0_r\bigr)$ as in Example \ref{exam-qpf}(3).  
Its interpretation has eigenvalue $1/2$ on $|\Phi^+\rangle$ and
eigenvalue $-1/2$ on the orthogonal complement of this vector. Therefore,
$$\langle\Phi^+|\llbracket D_{qr}\rrbracket|\Phi^+\rangle=\frac12>0,$$ 
and $D_{qr}$ is satisfiable in the sense of Definition~2.1. Equivalently,
the VC $E_{qr}\sqsubseteq\frac12 I_{qr}$ 
is false. Indeed, this violation cannot be detected using product states alone; that is, every satisfying state for $D_{qr}$ is entangled.
In contrast, $E_{qr}-I_{qr}$ is unsatisfiable because
$|\Phi^+\rangle\langle\Phi^+|-I_{qr}\sqsubseteq0$; this certifies the
valid VC $E_{qr}\sqsubseteq I_{qr}$.\end{example}

We notice the following connection between entailment and unsatisfiability: 

\begin{lem}\label{lem-sat-equiv}$A\Rightarrow B$ iff $A-B$ is unsatisfiable. 
\end{lem}

The next theorem gives some equivalent characterisations of satisfiability. The quantum state $\rho$ in Definition \ref{def-sat} can be a mixed state. The theorem shows that it is sufficient to consider pure states. It also shows that the satisfiability of a QPF is determined by the largest eigenvalue of its semantics. 

\begin{thm}\label{thm-sat}The following three statements are equivalent:\begin{enumerate}\item A QPF $C$ is satisfiable; \item There exists some pure state $|\psi\rangle$ such that $|\psi\rangle\models_+ C$; that is, $\langle\psi|\llbracket C\rrbracket|\psi\rangle>0$;
\item The largest eigenvalue of $\llbracket C\rrbracket$: $\lambda_{\max}(\sem C)>0$.\end{enumerate} 
\end{thm}
\begin{proof} See Appendix \ref{proof-thm-sat}.\end{proof}

\subsection{Quantum SMT}\label{sec-cvar}

Now we turn to consider the SMT problem for general QPFs (with classical variables).

\begin{defn}Let $\Sigma$ be a set of classical first-order logical formulas. Then a QPF $C$ is satisfiable modulo the theory $\Sigma$ if there exists a classical state $\sigma$ such that $\sigma\models\Sigma$ and $\llbracket C\rrbracket_\sigma$ is satisfiable; that is, $\tr\left(\llbracket C\rrbracket_\sigma\rho\right)>0$ for some $\rho$. In this case, $(\sigma,\rho)$ is called a satisfying classical-quantum-state (cq-state for short).  
\end{defn}

The above definition is the syntactic version of Definition \ref{def-sat-p}.

\begin{example}[SMT requiring an entangled witness] On qubits $q,r$, define
\begin{align*}
 Z_e:=\mathbf{0}_{qr}-\mathbf{1}_{qr},\qquad
 X_e:=\mathbf{0}_{qr}+\mathbf{0}_{qr}.
\end{align*}
On the subspace spanned by $|00\rangle$ and $|11\rangle$, these are the
usual Pauli $Z$ and $X$ matrices; both vanish on its orthogonal
complement. They do not commute. 

Let $x,y$ be classical real variables. Consider the parameterised QPF: 
\begin{equation*}
 A(x,y):=\frac12 I_{qr}+\frac14(x Z_e+y X_e),
 \qquad B:=\frac34 I_{qr},
 \qquad C(x,y):=A(x,y)-B.
\end{equation*}
Background
arithmetic is the theory of real numbers; all classical constraints below
are interpreted in this theory. In the ordered basis
$|00\rangle,|01\rangle,|10\rangle,|11\rangle$, we have
\begin{equation*}
 \llbracket C(x,y)\rrbracket=\frac14
 \begin{pmatrix}
  x-1&0&0&y\\
  0&-1&0&0\\
  0&0&-1&0\\
  y&0&0&-x-1
 \end{pmatrix}.
\end{equation*}
The two nonconstant eigenvalues come from the block on
$\operatorname{span}\{\langle 00\rangle,|11\rangle\}$. The complete spectrum is
\begin{equation}
 \operatorname{spec} \llbracket C(x,y)\rrbracket=
 \left\{\frac{-1+\sqrt{x^2+y^2}}4,
         \frac{-1-\sqrt{x^2+y^2}}4,
         -\frac14,-\frac14\right\},
 \label{eq:spectrum}
\end{equation}
counting multiplicities. Consequently,
\begin{equation}
\llbracket A(x,y)\rrbracket\sqsubseteq \llbracket B\rrbracket 
 \quad\Longleftrightarrow\quad x^2+y^2\leq1.
 \label{eq:disk}
\end{equation}
Moreover, $\llbracket A(x,y)\rrbracket$ is an effect for every $0\leq x,y\leq1$ because 
the eigenvalues of $\llbracket A(x,y)\rrbracket$ are
$1/2\pm\sqrt{x^2+y^2}/4,1/2,1/2$, which lie in $[0,1]$.

(2.1) Now we take the the theory: $$\Sigma:=\{x\geq0,\ y\geq0,\ x+y\leq1\}.$$ Then there exist no real $x,y$ and quantum state $|\psi\rangle$
such that $x,y\geq0$, $x+y\leq1$, and
$\langle\psi |\llbracket C(x,y)\rrbracket |\psi\rangle>0$; that is, 
$C(x,y)$ is unsatisfiable modulo $\Sigma$. Therefore, we have the valid verification condition
\begin{equation}
 \Sigma\models A(x,y)\sqsubseteq B.
 \label{eq:valid}
\end{equation}

(2.2) Replace $\Sigma$ by the weaker assumptions
\begin{equation}
 \Sigma_0:=\{0\leq x\leq1,\ 0\leq y\leq1\}.
 \label{eq:weak}
\end{equation}
The valuation $x=y=1$ satisfies $\Sigma_0$, and the normalised entangled
state
\[
 |\psi\rangle=\frac{2|00\rangle+|11\rangle}{\sqrt5}
\]
has
\[
 \langle\psi| Z_e |\psi\rangle=\frac35,
 \qquad
 \langle\psi| X_e|\psi\rangle=\frac45.
\]
Therefore,
\begin{equation}
 \langle\psi| C(1,1)|\psi\rangle
 =\frac14\left(\frac35+\frac45-1\right)
 =\frac1{10}>0.
 \label{eq:witness}
\end{equation}
Thus $C(x,y)$ is satisfiable modulo $\Sigma_0$, witnessed jointly by
$x=y=1$ and $|\psi\rangle$, and
\begin{equation}
 \Sigma_0\not\models A(x,y)\sqsubseteq B.
 \label{eq:invalid}
\end{equation}
The same witness is inadmissible under $\Sigma$ because $x+y=2>1$.
Hence the classical assumptions are essential to the validity of the VC.

For the classical state $x=y=1$, no product state witnesses a
violation. To see this, write normalised one-qubit states as
$|a\rangle=a_0 |0\rangle+a_1|1\rangle$ and $|b\rangle=b_0|0\rangle+b_1|1\rangle$.
Using their normalisation,
\begin{align*}
 4\langle ab|C(1,1)|ab\rangle
 &=2\operatorname{Re}(\overline{a_0b_0}a_1b_1)
       -|a_0b_1|^2-|a_1b_0|^2-2|a_1b_1|^2\\
 &\leq-\bigl(|a_0b_1|-|a_1b_0|\bigr)^2-2|a_1b_1|^2
 \leq0.
\end{align*}\end{example}

Lemma \ref{lem-sat-equiv} and Theorem \ref{thm-sat} can be straightforwardly generalised to the case of SMT. 

\begin{lem}$\Sigma\models A\Rightarrow B$ iff $A-B$ is unsatisfiable modulo the theory $\Sigma$. 
\end{lem}

\begin{thm}\label{thm-smt}The following three statements are equivalent:\begin{enumerate}\item A QPF $C$ is satisfiable modulo the theory $\Sigma$; \item There exists some cq-state $(\sigma,|\psi\rangle)$ such that $\sigma\models\Sigma$ and $\langle\psi|\llbracket C\rrbracket_\sigma|\psi\rangle>0$;
\item There exists some classical state $\sigma$ such that $\sigma\models\Sigma$ and the largest eigenvalue of $\llbracket C\rrbracket_\sigma$: $\lambda_{\max}(\sem C_\sigma)>0$.\end{enumerate} 
\end{thm}
  
\section{Solving Quantum SAT and SMT Problems}\label{sec-sa-mt} 

As discussed earlier, quantum program verification relies heavily on solving the following two problems:
\begin{prob}[Quantum SAT Problem]\label{prob-sat}
Given a closed QPF $C$, find a state $|\psi\rangle$ satisfying $C$, or return NO if $C$ is unsatisfiable.
\end{prob}

\begin{prob}[Quantum SMT Problem]\label{prob-smt}
Given a set $\Sigma$ of classical first-order formulas and a QPF $C$, find a cq-state $(\sigma,|\psi\rangle)$ satisfying $C$ modulo $\Sigma$, or return NO if $C$ is unsatisfiable modulo $\Sigma$.
\end{prob}
In this section, we develop algorithms for solving these two problems. Since the quantum SMT problem is undecidable in general, our algorithm for quantum SMT is designed to solve the problem under certain assumptions, which will be explicitly stated in Subsection \ref{sec-q-smt}.

A straightforward approach is to compute the largest eigenvalue of the Hermitian operator $\llbracket C\rrbracket$ or $\llbracket C\rrbracket_\sigma$ and then apply Theorem \ref{thm-sat} or Theorem \ref{thm-smt} to determine whether $C$ is satisfiable. However, this approach generally requires constructing and manipulating a matrix of dimension $2^n\times 2^n$ for a system of $n$ qubits, which becomes computationally prohibitive as $n$ increases. Moreover, it does not directly exploit the syntactic structure of $C$. An alternative approach, inspired by classical SAT and SMT solving techniques \cite{Mar, Barrett, Leo11}, is to first transform $C$ into a suitable normal form and then develop algorithms that exploit the structure of this normal form to solve the corresponding satisfiability problems. In this section, we pursue this second, syntax-based approach. We have already established in Theorem \ref{thm-normal-form} that every QPF can be transformed into an additive normal form. An algorithm implementing this transformation is given in Appendix \ref{app-normal-form}. Thus, throughout this section, we assume that $C\equiv N=\sum_i\lambda_i N_i$, where $N$ is in additive normal form.

\paragraph{\textbf{A common framework}}
Both algorithms for quantum SAT and SMT in Figures~\ref{fig:solve-sat} and~\ref{fig:main} use a Hermitian quadratic form on a
space of coefficient vectors. For an ambient predicate matrix
$A$ and a matrix $J$ whose columns are trial vectors, put $M=J^\dagger J$ and $T=J^\dagger A J.$ Then 
a vector $|c\rangle$ with $\langle c|T|c\rangle>0$ gives the normalised witness
\begin{equation}\label{eq:lift-witness}
 \mathbf{Lift}\stackrel{\triangle}{=}\mathbf{Lift}(J,M,|c\rangle)
 :=\frac{J|c\rangle}{\sqrt{\langle c|M|c\rangle}}\ \mbox{such that}\ 
 \langle\mathbf{Lift}\ |A\ |
                \mathbf{Lift}\rangle
 =\frac{\langle c|T|c\rangle}{\langle c|M|c\rangle}>0.
\end{equation}
The denominator is positive because
$\langle c|M|c\rangle=\|J|c\rangle\|^2$, and $J|c\rangle=0$ would imply
$\langle c|T|c\rangle=0$.

Figure~\ref{fig:solve-sat} grows a trial basis $J=B$ for one
closed predicate. Figure~\ref{fig:main} instead uses a complete
symbolic factor space $J(x)$ and searches the classical
parameters. Both use the same procedure
$\mathbf{PosDir}$ in Figure~\ref{fig:positive} and the same
witness map~\eqref{eq:lift-witness}. The SMT procedure
$\mathbf{TracePos}$ records executions of this shared
procedure.

\paragraph{\textbf{Exact arithmetic assumption}}
Local matrix entries and scalar coefficients are assumed to
have effective representations supporting arithmetic,
conjugation, equality tests, and sign tests for real
expressions. Effective algebraic-number representations
suffice; in particular, the usual Clifford+$T$ gates have
algebraic entries. Normalisation may be expressed using a
positive square root. These are assumptions on the input
representation, rather than claims about arbitrary real
constants. The nomial solver alone needs only arithmetic and
zero testing. An implementation that cannot complete a
required exact computation reports $\mathbf{UNKNOWN}$.

\subsection{Solving Quantum SAT}\label{sec-alg-sat}

In this subsection, we present an algorithm for solving the quantum SAT problem. 

\subsubsection{SAT for Nomials}\label{sec-sat-nom} Let us begin with the simple case of nomials:
\begin{prob}\label{prob-nomials}
Given a closed nomial $N$, find a quantum state $\ket\psi$ such that $\bra\psi\sem N\ket\psi>0$, or report that no such state exists.
\end{prob}

The key to solving this problem is the following lemma:
\begin{lem}[Constructive rank-one factorisation]\label{thm:factor}
For each closed nomial $N$, define an unnormalised vector $|v_N\rangle$ by
\begin{align*}
 |v_{0_q}\rangle&=\ket0_q,&|v_{1_q}\rangle&=\ket1_q,&|v_{A\otimes B}\rangle&=|v_A\rangle\otimes |v_B\rangle,\\
 |v_{[i\triangleright j]_q(A)}\rangle
   &=(\ket i_q\bra j\otimes I)|v_A\rangle,&|v_{U[\bar q](A)}\rangle&=U_{\bar q}^{\dagger}|v_A\rangle,&|v_{M_m[\bar q](A)}\rangle&=(M_m)_{\bar q}^{\dagger}|v_A\rangle.
\end{align*} Then: \begin{enumerate}\item $\sem N=|v_N\rangle\langle v_N|.$

\item Let $p_N=\|v_N\|^2$. Then $N\text{ is satisfiable}
 \iff |v_N\rangle\ne0
 \iff p_N>0.$
\item If $p_N>0$, then $\ket{\psi_N}=\frac{|v_N\rangle}{\sqrt{p_N}}$ is a satisfying state of $N$. 
\end{enumerate}
\end{lem}

\begin{proof} (1) can be easily proved by induction on the syntax of $N$, and (2) and (3) immediately follow.
\end{proof}

Figure~\ref{fig:nomial-solver} implements this lemma.
For a parameterised nomial $N(x)$, the same recursion computes
a symbolic vector $v_N(x)$ and establishes the factorisation
at every admissible classical valuation. This pointwise
observation is used in the SMT algorithm.
\begin{figure}[!htbp]
\centering
\begin{minipage}{0.98\linewidth}
\small
\hrule
\smallskip
\textbf{Input:} A closed nomial $N$, with exact local matrix entries.\par
\textbf{Output:} A normalised pure state $\ket\psi$ satisfying
$N$, or $\mathbf{UNSAT}$.\par
\smallskip
\hrule
\medskip
\renewcommand{\arraystretch}{1.12}
\begin{tabular}{@{}>{\scriptsize}r@{\quad}l@{}}
1 & \textbf{function} \textsc{Factor}$(N)$\\
2 & \quad\textbf{match} $N$ \textbf{with}\\
3 & \qquad\textbf{case} $0_q$: \textbf{return} $\ket0_q$\\
4 & \qquad\textbf{case} $1_q$: \textbf{return} $\ket1_q$\\
5 & \qquad\textbf{case} $A\otimes B$:
    \textbf{return} $\textsc{Factor}(A)\otimes\textsc{Factor}(B)$\\
6 & \qquad\textbf{case} $[i\triangleright j]_q(A)$:
    \textbf{return} $(\ket i_q\bra j\otimes I)\textsc{Factor}(A)$\\
7 & \qquad\textbf{case} $U[\bar q](A)$:
    \textbf{return} $U_{\bar q}^{\dagger}\textsc{Factor}(A)$\\
8 & \qquad\textbf{case} $M_m[\bar q](A)$:
    \textbf{return} $(M_m)_{\bar q}^{\dagger}\textsc{Factor}(A)$\\
9 & \quad\textbf{end match}\\
10 & \textbf{end function}\\[6pt]
11 & \textbf{function} \textsc{SolveNomial}$(N)$\\
12 & \quad$|v\rangle\gets\textsc{Factor}(N)$\\
13 & \quad\textbf{if} $|v\rangle=0$ \textbf{then}\\
14 & \qquad\textbf{return} $\mathbf{UNSAT}$\\
15 & \quad\textbf{end if}\\
16 & \quad$p\gets \langle v|v\rangle$\\
17 & \quad\textbf{return} $|v\rangle/\sqrt p$\\
18 & \textbf{end function}
\end{tabular}
\medskip
\hrule
\end{minipage}
\caption{Nomial factorisation and exact satisfiability solving.
The vector is retained without intermediate normalisation.
All local operators act on the indicated qubits and as the
identity elsewhere.}
\label{fig:nomial-solver}
\end{figure}
It returns $\mathbf{UNSAT}$ exactly when $N$ is unsatisfiable. Otherwise it returns
a normalised pure state satisfying $N$.
 
\subsubsection{SAT by Subspace Expansion}\label{sec-sat-expan} Now we consider a general closed QPF $C\equiv\sum_{i=1}^m\lambda_iN_i$ in additive normal form. Let
$Q=\bigcup_i\qv(N_i)$, and $Q_i=\qv(N_i)$, $R_i=Q\setminus Q_i$ for every $i$. By Lemma 6.1,
we can assume that $\sem{N_i}=|v_i\rangle\langle v_i|$. Define $F_i:\hs_{R_i}\longrightarrow\hs_Q$ by $F_i |z\rangle=|v_i\rangle\otimes|z\rangle,$ 
where the tensor permutation into the fixed order of $Q$
is implicit. \begin{equation}\label{eq:seeds}
 g_{i,z}=|v_i\rangle\otimes|z\rangle,\qquad
 z\in\{0,1\}^{R_i}.
\end{equation}
Then the factorisation of the ambient predicate is $A:=\sem C=\sum_i\lambda_iF_iF_i^\dagger.$ 
It provides an operator action without constructing $A$:
\begin{equation}\label{eq:apply}
 \mathbf{Apply}(w)=\sum_i\lambda_iF_i(F_i^\dagger w)
\end{equation}
where each term contracts the $Q_i$ indices of $w$ against
$\langle v_i|$ and tensors the result with $|v_i\rangle$.

\paragraph{Main algorithm} Our algorithm for quantum SAT is presented in Figure~\ref{fig:solve-sat}. It maintains an orthogonal,
unnormalised basis $B$ and its images $Y=AB$. At each
successful insertion it uses
$J=B$, $M=B^\dagger B$, and $T=B^\dagger Y$ in the
common framework described above. A positive
direction immediately yields a witness. If no witness is
found, the algorithm includes every positive-term generator
and closes the space under $A$. Only after this process is
complete does it return $\mathbf{UNSAT}$.
\begin{figure}[!htbp]
\centering
\begin{minipage}{\linewidth}
\small\hrule\smallskip
\textbf{Input:} A closed additive normal form $C=\sum_i\lambda_iN_i$.\par
\textbf{Output:} $(\mathbf{SAT},|\psi\rangle)$ such that 
$\|\psi\|=1$ and $|\psi\rangle$ satisfies $C$, or
$\mathbf{UNSAT}$.\par
\textbf{Shared data:} The local routine $\mathbf{Insert}$
uses $B$, $Y$, and $\mathbf{Apply}$.\par
\smallskip\hrule\medskip
\renewcommand{\arraystretch}{1.08}
\begin{tabular}{@{}>{\scriptsize}r@{\quad}l@{}}
1 & \textbf{function} $\mathbf{QSAT}(C)$\\
2 & \quad Compute $v_i=\mathbf{Factor}(N_i)$ and the data in~\eqref{eq:seeds}\\
3 & \quad $B\gets[\,]$; $Y\gets[\,]$\\
4 & \quad \textbf{for each} $i$ with $\lambda_i>0$, in input order, \textbf{do}\\
5 & \qquad \textbf{for each} $z\in\{0,1\}^{R_i}$ \textbf{do}\\
6 & \qquad\quad $\psi\gets\mathbf{Insert}(g_{i,z})$\\
7 & \qquad\quad \textbf{if} $\psi\ne\mathbf{NONE}$
      \textbf{then return} $(\mathbf{SAT},\psi)$\\
8 & \qquad \textbf{end for}\\
9 & \quad \textbf{end for}\\
10 & \quad $j\gets1$\\
11 & \quad \textbf{while} $j\leq\text{number of columns of }B$ \textbf{do}\\
12 & \qquad $w\gets Y_j$; $j\gets j+1$\\
13 & \qquad $\psi\gets\mathbf{Insert}(w)$\\
14 & \qquad \textbf{if} $\psi\ne\mathbf{NONE}$
      \textbf{then return} $(\mathbf{SAT},\psi)$\\
15 & \quad \textbf{end while}\\
16 & \quad \textbf{return} $\mathbf{UNSAT}$\\
17 & \textbf{end function}\\[4pt]
18 & \textbf{local function} $\mathbf{Insert}(w)$\\
19 & \quad $r\gets w-\displaystyle\sum_{b\text{ a column of }B}
                    b\,\frac{b^\dagger w}{b^\dagger b}$\\
20 & \quad \textbf{if} $r=0$ \textbf{then return} $\mathbf{NONE}$\\
21 & \quad Append $r$ to $B$; append $\mathbf{Apply}(r)$ to $Y$\\
22 & \quad Update $M=B^\dagger B$ and $T=B^\dagger Y$\\
23 & \quad $c\gets\mathbf{PosDir}(T,\mathbf{Exact})$\\
24 & \quad \textbf{if} $c=\mathbf{NONE}$ \textbf{then return} $\mathbf{NONE}$\\
25 & \quad \textbf{return} $\mathbf{Lift}(B,M,c)$\\
26 & \textbf{end local function}
\end{tabular}
\medskip\hrule
\end{minipage}
\caption{Quantum SAT by subspace expansion. The common
quadratic-form test is applied to a growing trial space
$J=B$. The loop bound grows when a column is appended.
An unsuccessful insertion is not a global negative answer:
the final space must include all positive generators and
their closure under the predicate action.}
\label{fig:solve-sat}
\Description{A growing orthogonal trial space is tested for
a positive quadratic direction and closed under the
predicate action when necessary.}
\end{figure}

\paragraph{Positive-direction procedure}
The procedure $\mathbf{PosDir}$ in Figure~\ref{fig:positive} is called by both the algorithms for quantum SAT and SMT in Figures~\ref{fig:solve-sat} and \ref{fig:main}.
Its second argument is a comparison procedure:
$\mathbf{Exact}$ evaluates a numerical real predicate,
whereas the SMT comparison procedure evaluates it at a
sample valuation and records its symbolic condition.
All index scans and permutations use fixed order.
The arithmetic in the figure is ordinary exact arithmetic
for a numerical input and symbolic arithmetic for a
symbolic input. The same elimination instructions are
used in both cases.
\begin{figure}[!htbp]
\centering
\begin{minipage}{\linewidth}
\small\hrule\smallskip
\textbf{Input:} A $k\times k$ Hermitian form $R$ and a
comparison procedure $\mathit{Test}$.\par
\textbf{Output:} $|c\rangle$ with $\langle c|R|c\rangle>0$, or
$\mathbf{NONE}$, at the valuation used by $\mathit{Test}$.\par
\smallskip\hrule\medskip
\renewcommand{\arraystretch}{1.10}
\begin{tabular}{@{}>{\scriptsize}r@{\quad}l@{}}
1 & \textbf{function} $\mathbf{PosDir}(R,\mathit{Test})$; $k=\operatorname{rows}(R)$\\
2 & \quad \textbf{for} $i=1,\ldots,k$ \textbf{do}\\
3 & \qquad \textbf{if} $\mathit{Test}(R_{ii}>0)$
      \textbf{then return} $e_i$\\
4 & \quad \textbf{end for}\\
5 & \quad \textbf{for} $i=1,\ldots,k$ \textbf{do}\\
6 & \qquad \textbf{if} $\mathit{Test}(R_{ii}<0)$ \textbf{then}\\
7 & \qquad\quad Put index $i$ first:
      $ R=\begin{pmatrix}a&b^\dagger\\b&E\end{pmatrix}$\\
8 & \qquad\quad $S\gets E-bb^\dagger/a$\\
9 & \qquad\quad $y\gets\mathbf{PosDir}(S,\mathit{Test})$\\
10 & \qquad\quad \textbf{if} $y=\mathbf{NONE}$
       \textbf{then return} $\mathbf{NONE}$\\
11 & \qquad\quad \textbf{return} $\binom{-b^\dagger y/a}{y}$\\
12 & \qquad \textbf{end if}\\
13 & \quad \textbf{end for}\\
14 & \quad \textbf{for each} $i<j$, in fixed order, \textbf{do}\\
15 & \qquad $h\gets R_{ij}$\\
16 & \qquad \textbf{if} $\mathit{Test}(|h|^2>0)$
       \textbf{then return} $e_i+\overline h e_j$\\
17 & \quad \textbf{end for}\\
18 & \quad \textbf{return} $\mathbf{NONE}$\\
19 & \textbf{end function}
\end{tabular}
\medskip\hrule
\end{minipage}
\caption{Exact quadratic-form procedure. With
$\mathit{Test}=\mathbf{Exact}$, $\mathbf{NONE}$ means
$R\preceq0$. The SMT wrapper in Figure~\ref{fig:tracked}
uses this same code with a comparison procedure that
records the arithmetic path. A zero-dimensional form
returns $\mathbf{NONE}$.}
\label{fig:positive}
\Description{Hermitian quadratic elimination with a
comparison procedure supplied by the caller.}
\end{figure}
Negative pivots justify the Schur-complement divisions.
If no positive or negative diagonal exists, every diagonal
is zero, and a nonzero off-diagonal $h$ gives value
$2|h|^2$ at $e_i+\overline h e_j$.

\subsection{Solving Quantum SMT}\label{sec-q-smt} 
Let $C(x)=\sum_{i=1}^{m}\lambda_i(x)N_i(x)$ 
be a QPF in additive normal form, where $x$
is a tuple of classical parameters, each $\lambda_i(x)$ is real-valued,
and each $N_i(x)$ is a nomial. We write $\Sigma=\Sigma(x)$ for the classical constraints.
The quantum SMT problem asks for a classical valuation $\sigma$ and
a normalised quantum state $|\psi\rangle$ such that $\sigma\models\Sigma$ and $\langle\psi|\sem C_\sigma|\psi\rangle>0.$

\paragraph{A decidable fragment} As pointed out at the beginning of this section, the general quantum SMT problem is undecidable. So, we only consider the following case: 
 \begin{enumerate}
\item The formula syntax and its finite qubit register are
      independent of the valuation of $x$.
\item The parameters are real, and the finitely represented
      constraints $\Sigma(x)$ are a Boolean combination of
      polynomial equalities and inequalities with effective
      algebraic coefficients.
\item Scalar coefficients and real and imaginary parts of
      local matrix entries are rational functions of $x$,
      or have exact finite semialgebraic graph encodings.
      Include any graph variables in $x$ and let $\Delta(x)$
      contain the graph, validity, and denominator conditions.
\item $\mathbf{Model}$ is a complete model-producing solver
      for these real-arithmetic queries and returns exact
      algebraic valuations.
\end{enumerate}

\paragraph{A complete symbolic trial space} Before describing the algorithm for quantum SMT problem, let us first introduce the 
procedure $\mathbf{Reduce}(C)$. 
The factorisation of Subsection~\ref{sec-sat-expan} applies
pointwise: $F_i(x):\hs_{R_i}\longrightarrow\hs_Q$ with 
 $F_i(x)|z\rangle=|v_i(x)\rangle\otimes|z\rangle.$ Put
$d=2^{|Q|}$, $r_i=2^{|R_i|}$, and $L=\sum_i r_i$, and define
\begin{align}
 A(x):=\ &\sem C_x
       =\sum_i\lambda_i(x)F_i(x)F_i(x)^\dagger,
       \label{eq:A}\\
 J(x):=[F_1(x)\ \cdots\ F_m(x)] &\in\mathbb C^{d\times L},\qquad 
 D(x):=\operatorname{diag}
       (\lambda_1(x)I_{r_1},\ldots,\lambda_m(x)I_{r_m}).
       \label{eq:D}
\end{align}
Then $A(x)=J(x)D(x)J(x)^\dagger.$ 
The common framework now gives
\begin{equation}\label{eq:MT}
 M(x)=J(x)^\dagger J(x),\qquad
 T(x)=M(x)D(x)M(x)=J(x)^\dagger A(x)J(x).
\end{equation}
In particular, $\langle c|M(x)|c\rangle=\|J(x)c\|^2$ and $\langle c|T(x)|c\rangle=(J(x)|c\rangle)^\dagger A(x)(J(x)|c\rangle).$
Here, $|c\rangle$ is a vector of reduced coordinates, not a
normalised physical state. The Gram matrix $M(x)$ may be
singular and its rank may vary with $x$; it is never
inverted. Blockwise,
\[
 M_{ij}=F_i^\dagger F_j,\qquad
 T_{ij}=\sum_k\lambda_kF_i^\dagger F_kF_k^\dagger F_j,
\]
so the full matrix $A(x)$ need not be formed. We can show that for every admissible $x$, $A(x)$ has a positive quadratic
direction iff $T(x)$ does.

The procedure $\mathbf{Reduce}(C)$ returns the triple $(T(x),J(x),M(x))$ defined in \eqref{eq:D} and 
\eqref{eq:MT}. If all nomials act on $Q$, then $L=m$.
If the factors are constant, an optional smaller triple
uses a constant basis $B_0$ of their joint column space:
\[
 J=B_0,\qquad M=B_0^\dagger B_0,\qquad
 T(x)=\sum_i\lambda_i(x)B_0^\dagger F_iF_i^\dagger B_0.
\]
This has the same completeness property and permits
factor computations to be reused. A basis valid at only
one valuation cannot be reused without a uniform coverage
argument.

\paragraph{Main algorithm} Our algorithm for quantum SMT problem is presented in 
Figure~\ref{fig:main}. It uses the complete triple above.
The classical solver supplies a candidate valuation;
the shared quadratic-form procedure checks its quantum
satisfiability. Success uses exactly the witness map
\eqref{eq:lift-witness}. Failure produces a condition
$\Gamma(x)$ certifying a whole region of unsatisfiable
valuations, which the next classical query excludes.
\begin{figure}[!htbp]
\centering
\begin{minipage}{\linewidth}
\small\hrule\smallskip
\textbf{Input:} $\Sigma(x)$ and $C(x)=\sum_i\lambda_i(x)N_i(x)$
in the stated decidable fragment.\par
\textbf{Output:} $(\mathbf{SAT},(\sigma,|\psi\rangle))$ with a
satisfying cq-state, or $\mathbf{UNSAT}$; a resource-limited
run may return $\mathbf{UNKNOWN}$.\par
\smallskip\hrule\medskip
\renewcommand{\arraystretch}{1.10}
\begin{tabular}{@{}>{\scriptsize}r@{\quad}l@{}}
1 & \textbf{function} $\mathbf{QSMT}(\Sigma,C)$\\
2 & \quad $(T(x),J(x),M(x))\gets\mathbf{Reduce}(C)$\\
3 & \quad $\Phi(x)\gets\Sigma(x)\wedge\Delta(x)$\\
4 & \quad \textbf{while true do}\\
5 & \qquad $(\mathit{status},\sigma)\gets\mathbf{Model}(\Phi)$\\
6 & \qquad \textbf{if} $\mathit{status}=\mathbf{UNSAT}$
      \textbf{then return} $\mathbf{UNSAT}$\\
7 & \qquad \textbf{if} $\mathit{status}=\mathbf{UNKNOWN}$
      \textbf{then return} $\mathbf{UNKNOWN}$\\
8 & \qquad $(c(x),\Gamma(x))\gets\mathbf{TracePos}(T(x),\sigma)$\\
9 & \qquad \textbf{if} $c\ne\mathbf{NONE}$ \textbf{then}\\
10 & \qquad\quad $c_0\gets c(\sigma)$\\
11 & \qquad\quad $\psi\gets\mathbf{Lift}(J(\sigma),M(\sigma),c_0)$\\
12 & \qquad\quad \textbf{return}
       $(\mathbf{SAT},(\sigma_{\rm orig},\psi))$\\
13 & \qquad \textbf{end if}\\
14 & \qquad Polynomialise $\Gamma$, retaining its denominator conditions\\
15 & \qquad $\Phi\gets\Phi\wedge\neg\Gamma$\\
16 & \quad \textbf{end while}\\
17 & \textbf{end function}
\end{tabular}
\medskip\hrule
\end{minipage}
\caption{Quantum SMT using the same quadratic-form test
and witness reconstruction as Figure~\ref{fig:solve-sat}.
The search is over classical valuations. A failed quantum
check excludes its certified arithmetic region, rather
than only its sampled point. The restriction
$\sigma_{\rm orig}$ omits auxiliary graph variables.}
\label{fig:main}
\Description{A classical model search invokes a traced
execution of the common quantum test and excludes
certified regions after failed checks.}
\end{figure}

\paragraph{Recording the shared quantum test}
The algorithm in Figure~\ref{fig:main} calls the procedure $\mathbf{TracePos}$ in
Figure~\ref{fig:tracked}, which is a wrapper around
$\mathbf{PosDir}$, not a duplicate of its recursion.
It retains the symbolic entries of $T(x)$ while using
$\sigma$ to decide every comparison. 
For a real expression $f$, let $\operatorname{Dom}(f)$
contain its inherited denominator conditions. These are
retained through simplification, including cancellations.
In $\mathbf{Observe}(f\diamond0)$, $\diamond$ is $>$ or
$<$; all comparisons in Figure~\ref{fig:positive} are
of this form, since $|h|^2$ is real. Every pivot division
is justified by an observed strict negative comparison.
\begin{figure}[!htbp]
\centering
\begin{minipage}{\linewidth}
\small\hrule\smallskip
\textbf{Input:} Symbolic Hermitian $T(x)$ and an exact
admissible valuation $\sigma$.\par
\textbf{Output:} $(c(x),\Gamma(x))$ or
$(\mathbf{NONE},\Gamma(x))$.\par
\smallskip\hrule\medskip
\renewcommand{\arraystretch}{1.12}
\begin{tabular}{@{}>{\scriptsize}r@{\quad}l@{}}
1 & \textbf{function} $\mathbf{TracePos}(T,\sigma)$\\
2 & \quad $\Gamma\gets\mathsf{true}$\\
3 & \quad $c\gets\mathbf{PosDir}(T,\mathbf{Observe})$\\
4 & \quad \textbf{return} $(c,\Gamma)$\\
5 & \textbf{end function}\\[4pt]
6 & \textbf{local function} $\mathbf{Observe}(f\diamond0)$\\
7 & \quad $b\gets$ exact truth value of $f(\sigma)\diamond0$\\
8 & \quad $\Gamma\gets\Gamma\wedge\operatorname{Dom}(f)$\\
9 & \quad \textbf{if} $b$ \textbf{then}
          $\Gamma\gets\Gamma\wedge(f\diamond0)$\\
10 & \quad \textbf{else}
          $\Gamma\gets\Gamma\wedge\neg(f\diamond0)$\\
11 & \quad \textbf{return} $b$\\
12 & \textbf{end local function}
\end{tabular}
\medskip\hrule
\end{minipage}
\caption{Tracing the common procedure in
Figure~\ref{fig:positive}. The local comparison routine
shares $\sigma$ and $\Gamma$. Numerical evaluations
choose the path; symbolic predicates describe all
valuations following that path.}
\label{fig:tracked}
\Description{A comparison wrapper records the symbolic
conditions from an execution of the common elimination
procedure at a sampled classical valuation.}
\end{figure} 
Every condition recorded in $\Gamma$ holds at $\sigma$.
Any admissible valuation satisfying $\Gamma$ follows the
same arithmetic path, with the same divisions defined.
Consequently,
\begin{equation}\label{eq:guard-certificate}
 \mathbf{TracePos}(T,\sigma)=(\mathbf{NONE},\Gamma)
 \ \Longrightarrow\
 \bigl(\Delta(x)\wedge\Gamma(x)\Rightarrow T(x)\preceq0\bigr).
\end{equation}
It then certifies quantum
unsatisfiability throughout the region being excluded.
 
\section{Conclusion}\label{sec-concl}

In this paper, we have identified a class of SAT and SMT problems arising naturally in quantum program verification. We introduced a formal syntax for quantum predicates, enabling these quantum SAT and SMT problems to be formulated at the syntactic level. We further developed a series of logical laws for symbolic reasoning about quantum predicates and, in particular, established an additive normal form for them. Building on these theoretical foundations, we developed, with the assistance of AI, algorithms for solving the quantum SAT and SMT problems.

An immediate direction for future research is to design and implement efficient solvers for these problems. We expect that such solvers will significantly improve the practicality and scalability of quantum program verification based on quantum Hoare logic (QHL). We also anticipate that they will find applications beyond quantum program verification, for example, in symbolic execution and model checking of quantum systems.

The algorithms presented in Section \ref{sec-sa-mt} should be regarded as a first step towards the development of efficient quantum SAT and SMT solving techniques. An important direction for future research is to develop more efficient classical algorithms that fully exploit the syntactic and semantic structures of quantum predicates. Furthermore, an intriguing question is whether quantum algorithms can be developed to solve these problems more efficiently than their classical counterparts.

From a theoretical perspective, classical SAT was the first decision problem shown to be NP-complete, a landmark result that laid the foundations of computational complexity theory and stimulated decades of research in theoretical computer science. In a similar spirit, we believe that investigating the computational complexity of the quantum SAT and SMT problems introduced in this paper, identifying their tractable fragments, and establishing appropriate complexity classifications constitute important directions for future theoretical research.

{\vskip 4pt}

\textbf{AI Use}: 
We used OpenAI's GPT-6.1 Sol Max to assist in constructing examples and developing the algorithms presented in Section \ref{sec-sa-mt}.

\newpage

\appendix
 
\section{Deferred Proofs}

\subsection{Proofs of Propositions \ref{laws-pos}-\ref{laws-eq}}\label{proof-laws-pos}

For Proposition \ref{laws-pos}, we only prove the inference rule ($\otimes$-Elim) here because other rules are easily to prove. By Lemma \ref{lem-hem}, we know that both $\llbracket A\rrbracket$ and $\llbracket B\rrbracket$ are Hermitian operators. Then we can assume that they have the following spectral decompositions:
\begin{equation*}\llbracket A\rrbracket=\sum_i\lambda_i |i\rangle\langle i|;\qquad \llbracket B\rrbracket=\sum_j\mu_j|j\rangle\langle j|\end{equation*} where $\lambda_i$'s and $\mu_j$'s are all real numbers. It follows that 
\begin{equation*}\llbracket A\otimes B\rrbracket=\sum_{i,j}\lambda_i\mu_j|ij\rangle\langle ij|.\end{equation*} By the assumption of $\models A\otimes B$, we have $\lambda_i\mu_j\geq 0$ for all $i,j$. Since $\neg A\equiv 0$, there must exist some $i_0$ such that $\lambda_{i_0}\neq 0$. Therefore, we only have the following two cases: 

\textbf{Case 1}. $\lambda_{i_0}>0$. Then for every $j$, we derive $\mu_j\geq 0$ from $\lambda_{i_0}\mu_j\geq 0$. So, it holds that $\models B$. By the assumption of $\neg B\equiv 0$, there must be some $j_0$ such that $\mu_{j_0}>0$. Consequently, for every $i$, we obtain $\lambda_i\geq 0$ from $\lambda_i\mu_{j_0}\geq 0$. Thus, $\models A$.

\textbf{Case 2}. $\lambda_{i_0}<0$. Then we can prove that $\models -A$ and $\models -B$ in a way similar to Case 1.   

For Proposition \ref{laws-entails}, the rule ($\otimes$-Rev) follows directly from the law ($\otimes$-Elim) in Proposition \ref{laws-pos}. Other laws are easy to prove by definition.   

All laws in Proposition \ref{laws-eq} can be straightforwardly proved by definition. 

\subsection{Proof of Theorem \ref{thm-sat}}\label{proof-thm-sat}

It is obvious that (2) implies (1). To prove that (1) implies (2), assume that $A$ is satisfiable; that is, $\tr(\llbracket A\rrbracket\rho)>0$ for some $\rho$. Since $\rho$ is a density operator, we have a spectral decomposition: $\rho=\sum_ip_i|\psi_i\rangle\langle\psi_i|$ with $0\leq p_i\leq 1$ for every $i$. Then it follows from 
$$\tr(\llbracket A\rrbracket\rho)=\sum_ip_i\langle\psi_i|A|\psi_i\rangle>0$$ that $p_{i_0}\langle\psi_{i_0}|A|\psi_{i_0}\rangle>0$ for some $i_0$. Since $p_{i_0}\geq 0$, it holds that $\langle\psi_{i_0}|A|\psi_{i_0}\rangle>0$. 

To prove that (3) implies (2), let $\lambda_{\max}(\llbracket A\rrbracket)$ stands for the largest eigenvalue of $\llbracket A\rrbracket$, and assume that $\lambda_{\max}(\llbracket A\rrbracket)>0$. We can simply choose an eigenvector of $\llbracket A\rrbracket$ corresponding to the largest eigenvalue: $|\psi\rangle=|\lambda_{\max}(\llbracket A\rrbracket)\rangle.$ Then it holds that $$\langle\psi|\llbracket A\rrbracket|\psi\rangle=\lambda_{\max}(\llbracket A\rrbracket)>0.$$

Finally, we prove that (2) implies (3) by refutation. Assume that $\langle\psi|A|\psi\rangle>0$ for some pure state $|\psi\rangle$, and $\lambda_{\max}(\llbracket A\rrbracket)>0$ is not true; that is, $\lambda_{\max}(\llbracket A\rrbracket)\leq 0$. Since $\llbracket A\rrbracket$ is Hermitian, we have a spectral decomposition:
$\llbracket A\rrbracket=\sum_i\lambda_i|\psi_i\rangle\langle\psi_i|$ where the eigenvalues $\lambda\leq\lambda_{\max}(\llbracket A\rrbracket)\leq 0$, and the eigenvectors $\{|\psi_i\rangle\}$ form an orthonormal basis of the Hilbert space $\hs_{\mathit{qv}(A)}$.  
Then we can write: $|\psi\rangle=\sum_ic_i|\psi_i\rangle.$ Consequently, it holds that $$\langle\psi|A|\psi\rangle=\sum_i\lambda_i|c_i|^2\leq 0$$ which contradicts to the assumption of $\langle\psi|A|\psi\rangle>0$.  

\section{Computing Additive Normal Forms of QPFs}\label{app-normal-form}

We showed in Theorem \ref{thm-normal-form} that every QPF (quantum predicate formula) can be transformed into additive normal form. In this section, we present an algorithm that implements such a transformation. This algorithm provides a basis for solving quantum SAT/SMT problems in Section \ref{sec-sa-mt}.  

\subsection{Notations} Let us first introduce some notations. We represent the output by a nonempty finite list
\[
 L=[(\lambda_1,N_1),\ldots,(\lambda_m,N_m)],\qquad
 \ListForm(L):=\sum_{i=1}^{m}\lambda_iN_i,
\]
where each $N_i$ is a nomial and coefficient $\lambda_i$ a real-valued expression. List concatenation is denoted by
$L\cat K$, and $[\,]$ denotes the empty list. The nomials need not all have the same qubit variables: addition already
extends its operands by the identity to their joint register. Thus, the
addition case can simply concatenate two lists. However, after
distributing a unary connective $\Phi$, some argument nomials may omit
qubits on which $\Phi$ acts. For example, $H[q](0_q+1_r)$ is well formed,
but $H[q](1_r)$ is not. An explicit extension is needed before applying
the connective to that term.

We write
\[
 \act(\Phi)=
 \begin{cases}
 \{q\}, & \Phi=[i\triangleright j]_q,\\
 \{q_1,\ldots,q_k\}, & \Phi=U[q_1,\ldots,q_k]
                  \text{ or } M_m[q_1,\ldots,q_k].
 \end{cases}
\]
For a nonempty finite register $R$, fix a qubit order and define the
basis nomials
\[
 E_{q,0}:=0_q,\qquad E_{q,1}:=1_q,\qquad
 P_x^R:=\bigotimes_{q\in R}E_{q,x(q)}
 \quad(x\in\{0,1\}^{R}).
\]
Their sum denotes $I_R$. For a nomial $N$ and a register $W$, let
$R=W\setminus\qv(N)$. The helper $\Extend(N,W)$ returns
\[
 \begin{cases}
 [N],&R=\varnothing,\\
 [N\otimes P_x^R:x\in\{0,1\}^{R}],&R\ne\varnothing.
 \end{cases}
\]
It therefore expands precisely the identity factors needed to make
$\Phi(N)$ well formed when $W=\act(\Phi)$.

\subsection{The normalisation algorithm}

The algorithm for computing the additive normal forms of QPFs is presented in Figure \ref{fig:anf-normalisation}. Before calling $\Norm$, expand abbreviations such as $I_q$, $I_Q$,
$-B$, $B-C$ and $\neg B$ according to Definition 3.1. The input to the
figure is then a QPF in the primitive grammar. The returned list $L$
represents the requested normal form $\ListForm(L)$.
\begin{figure}[!htbp]
\centering
\begin{minipage}{0.99\linewidth}
\small
\hrule
\smallskip
\textbf{Input:} A well-formed QPF $A$ with abbreviations expanded.\par
\textbf{Output:} A nonempty list $L=[(\lambda_i,N_i)]_{i=1}^{m}$ of
coefficient--nomial pairs with $A\equiv\ListForm(L)$.\par
\smallskip
\hrule
\medskip
\renewcommand{\arraystretch}{1.10}
\begin{tabular}{@{}>{\scriptsize}r@{\quad}l@{}}
1 & \textbf{function} $\Norm(A)$\\
2 & \quad\textbf{match} $A$ \textbf{with}\\
3 & \qquad\textbf{case} $0_q$ \textbf{or} $1_q$:
    \textbf{return} $[(1,A)]$\\
4 & \qquad\textbf{case} $\kappa B$:\\
5 & \qquad\quad\textbf{return}
    $[(\kappa\lambda,N):(\lambda,N)\in\Norm(B)]$\\
6 & \qquad\textbf{case} $B+C$:\\
7 & \qquad\quad\textbf{return} $\Norm(B)\cat\Norm(C)$\\
8 & \qquad\textbf{case} $B\otimes C$:\\
9 & \qquad\quad$L\gets\Norm(B)$; $K\gets\Norm(C)$\\
10 & \qquad\quad\textbf{return}
     $[(\lambda\mu,N\otimes P):(\lambda,N)\in L,
           (\mu,P)\in K]$\\
11 & \qquad\textbf{case} $\Phi(B)$,
     $\Phi\in\{[i\triangleright j]_q,U[\bar q],M_m[\bar q]\}$:\\
12 & \qquad\quad$L\gets[\,]$\\
13 & \qquad\quad\textbf{for each} $(\lambda,N)\in\Norm(B)$
     \textbf{do}\\
14 & \qquad\qquad\textbf{for each}
     $P\in\Extend(N,\act(\Phi))$ \textbf{do}\\
15 & \qquad\qquad\quad append $(\lambda,\Phi(P))$ to $L$\\
16 & \qquad\qquad\textbf{end for}\\
17 & \qquad\quad\textbf{end for}\\
18 & \qquad\quad\textbf{return} $L$\\
19 & \quad\textbf{end match}\\
20 & \textbf{end function}\\[6pt]
21 & \textbf{function} $\Extend(N,W)$\\
22 & \quad$R\gets W\setminus\qv(N)$\\
23 & \quad\textbf{if} $R=\varnothing$ \textbf{then}\\
24 & \qquad\textbf{return} $[N]$\\
25 & \quad\textbf{end if}\\
26 & \quad\textbf{return}
     $[N\otimes P_x^R:x\in\{0,1\}^{R}]$\\
27 & \textbf{end function}
\end{tabular}
\medskip
\hrule
\end{minipage}
\caption{Symbolic conversion of a QPF to additive normal form. Square
brackets denote lists, including list comprehensions. All coefficients
and quantum-operation parameters remain symbolic. The extension in
lines 14 and 21--26 ensures that every unary application is well formed.}
\label{fig:anf-normalisation}
\Description{Numbered pseudocode for converting a quantum predicate formula to additive normal form, including identity extension on missing qubits.}
\end{figure}

The algorithm retains zero coefficients and repeated nomials. This
avoids any dependence on scalar-expression equality tests or operator
equivalence tests, and guarantees a nonempty output even for the zero
operator. Optional simplifications may be performed afterwards.

\subsection{Correctness and termination}

For $S\subseteq Q$ and an operator $X$ on $S$, write
$X\uparrow Q=X\otimes I_{Q\setminus S}$, with tensor factors arranged
by qubit labels. Then we have: 

\begin{lemma}[Correctness of identity expansion]\label{lem:extend}
Let $N$ be a nomial, $S=\qv(N)$, and write $\Extend(N,W)=[P_1,\ldots,P_t].$ 
Then each $P_j$ is a nomial on
$S\cup W$, and for every classical valuation $\sigma$,
\[
 \sum_{j=1}^{t}\sem{P_j}_\sigma
 =\sem N_\sigma\uparrow(S\cup W).
\]
\end{lemma}
\begin{proof}
If $W\subseteq S$, the helper returns $[N]$. Otherwise set
$R=W\setminus S$. The tensor products are well formed because
$S\cap R=\varnothing$, and
\[
 \sum_{x\in\{0,1\}^{R}}
       \sem{N\otimes P_x^R}_\sigma
 =\sem N_\sigma\otimes
       \sum_{x\in\{0,1\}^{R}}|x\rangle\langle x|
 =\sem N_\sigma\otimes I_R.
\]
\end{proof}

\begin{theorem}[Constructive version of Theorem 4.1]
For every well-formed QPF $A$, the algorithm in Figure~\ref{fig:anf-normalisation}
terminates and returns a nonempty list
$L=[(\lambda_i,N_i)]_{i=1}^{m}$ such that:
\begin{enumerate}
\item every $N_i$ is a well-formed nomial;
\item $\bigcup_i\qv(N_i)=\qv(A)$;
\item for every classical valuation $\sigma$, with $Q=\qv(A)$,
\begin{equation}\label{eq:invariant}
 \sem A_\sigma
 =\sum_{i=1}^{m}\sigma(\lambda_i)
          \bigl(\sem{N_i}_\sigma\uparrow Q\bigr).
\end{equation}
\end{enumerate}
Consequently, $A\equiv\ListForm(L)$ and $\ListForm(L)$ is an additive normal
form. If $A$ is closed, all output coefficient expressions and nomials
are closed as well.
\end{theorem}

\begin{proof} We proceed by structural induction. Atoms give singleton lists. Scalar
multiplication multiplies each outer coefficient. Addition concatenates
the two lists; the semantics of addition provides exactly the cylindrical
extensions in \eqref{eq:invariant}.

For $B\otimes C$, the induction hypothesis gives two normal forms. Since
$\qv(B)\cap\qv(C)=\varnothing$, every generated tensor $N\otimes P$ is
well formed. Bilinearity of tensor product gives the Cartesian-product
list and coefficient $\lambda\mu$ in line 10.

For $\Phi(B)$, let $W=\act(\Phi)$ and $Q=\qv(B)$; well-formedness of
the input gives $W\subseteq Q$. For each input term $(\lambda,N)$, put
$S=\qv(N)$ and $S'=S\cup W$. By Lemma~\ref{lem:extend}, extension
replaces $N$ by nomials whose sum denotes
$\sem N_\sigma\uparrow S'$. The semantic map of $\Phi$ is real-linear
and acts only on $W$. Hence, writing $\Phi_{T,\sigma}$ for this map on
an ambient register $T\supseteq W$,
\begin{align*}
 \Phi_{Q,\sigma}(\sem N_\sigma\uparrow Q)
 &=\Phi_{S',\sigma}(\sem N_\sigma\uparrow S')\uparrow Q =\sum_{P\in\Extend(N,W)}
       \bigl(\sem{\Phi(P)}_\sigma\uparrow Q\bigr).
\end{align*}
Every $\Phi(P)$ is well formed because $W\subseteq\qv(P)$. This proves
\eqref{eq:invariant} for the unary case.

All lists are nonempty: atomic lists are nonempty, scalar maps preserve
length, concatenation and Cartesian products preserve nonemptiness, and
every call to $\Extend$ returns at least one nomial. Their supports have
the stated union because no terms are discarded and extension introduces
only qubits already in $Q$. No new classical variables are introduced.
Finally, recursive calls of $\Norm$ use proper subformulas, and every
extension enumerates a finite set. Thus the algorithm terminates.
\end{proof}
\end{document}